\documentclass[10pt,twocolumn]{article}

\usepackage[left=0.6in,right=0.6in,top=0.7in,bottom=0.7in]{geometry}
\usepackage{authblk}
\usepackage[super,sort&compress]{natbib}
\usepackage{amsmath}
\usepackage{booktabs}
\usepackage{tabularx}
\usepackage{array}
\usepackage{graphicx}
\usepackage{float}
\usepackage{setspace}
\usepackage[hidelinks]{hyperref}

\title{Quantum-Enhanced Machine-Learned Force Fields: A Hybrid End-to-End Workflow for Precursor Design in Semiconductor Atomic Layer Deposition}
\author[1]{Justin~Provazza\thanks{Correspondence: justin.provazza@ionq.co}}
\author[2]{Peder~Lyngby}
\author[1]{Alireza~Marefat~Khah}
\author[2]{Christoffer~Egeberg}
\author[1]{Alexis~Hocken}
\author[1]{Joshua~Goings}
\author[1]{Luning~Zhao}
\author[1]{Martin~Roetteler}
\author[2]{Søren~Smidstrup}
\author[1]{Chi~Chen\thanks{Correspondence: chi.chen@ionq.co}}
\affil[1]{IonQ, Inc., College Park, Maryland 20740, USA}
\affil[2]{Synopsys, Inc., Sunnyvale, California 94085, USA}
\date{}

\begin{document}
\singlespacing
\makeatletter
\twocolumn[
\begin{@twocolumnfalse}
\maketitle
\begin{abstract}
Machine-learned force fields enable atomistic simulation at scale but inherit accuracy limitations from their training data. Quantum simulation can contribute high accuracy labels for challenging electronic structure cases. However, QPU throughput may limit its ability to cover the configuration space required for reactive molecular simulation. Here, we triage configurations for targeted reference calculations and use a multifidelity machine learning framework to combine sparse high fidelity energies, including QC-AFQMC energies obtained with trial states prepared on a QPU, with dense DFT energies and forces. We integrate the multifidelity model with QuantumATK to allow high-throughput exploration of reaction networks based on molecular dynamics simulations. As a case in point, we explore methyl and hydrogen transfer steps in a trimethylaluminum (TMA)--ozone reaction network that is relevant to alumina atomic layer deposition. Relative to a model trained on DFT data, the hybrid multifidelity model lowers the methyl transfer barrier by 1.49\,kcal\,mol$^{-1}$ and raises the hydrogen transfer barrier by 7.23\,kcal\,mol$^{-1}$ at a finite temperature of 500\,K. By integrating QPU reference generation with GPU computing for model training and atomistic simulation, the workflow connects sparse quantum simulation data to predictions that require tens of billions of energy and force evaluations for the explored reaction steps.
\end{abstract}
\end{@twocolumnfalse}
]
\begingroup
\renewcommand{\thefootnote}{\fnsymbol{footnote}}
\footnotetext[1]{Correspondence: justin.provazza@ionq.co}
\footnotetext[2]{Correspondence: chi.chen@ionq.co}
\endgroup
\makeatother

The fabrication of advanced semiconductor devices increasingly depends on chemical processes that control material growth and interfaces at the atomic scale. Predictive atomistic simulation can help narrow down the best chemical candidates and experiments to test first. In recent years, advances in computing hardware and molecular simulation software have made such predictions more affordable for large scale systems. Graphics processing units (GPUs) provide the throughput needed to accelerate electronic structure calculations, train machine-learned force fields (MLFFs), and propagate the molecular dynamics ensembles required for statistical sampling.\cite{Batzner22_2453,Batatia22_11423,malone23_109,jiang24_162502} MLFFs trained on large electronic structure datasets return energies and forces at a small fraction of the reference cost across broad chemical spaces.\cite{Behler07_146401,Unke21_10142,Chen22_718,Batatia25_184110,Eastman23_11,Levine25_08762,Wood26_129391} These advancements have enabled large scale atomistic simulations that accelerate research and development in the semiconductor industry. 

However, the reliability of an MLFF remains limited by the accuracy of the underlying training labels. Most of the existing MLFF are trained with data calculated by the density functional theory (DFT). DFT is known to perform well in weakly correlated systems but can produce large errors in systems with strong correlation, such as in multiple bond stretch and breaking\cite{Cohen12_289}, as well as in transition metal complexes. Such systematic errors cannot be fixed by simply increasing the amount of training data. Moreover, predicted rates and product distributions are highly sensitive to errors in the underlying energy surface because reaction rates depend exponentially on activation free energies. An error of just 1\,kcal\,mol$^{-1}$ in a reaction barrier produces an approximately fivefold error in the rate at room temperature and can therefore lead to qualitatively incorrect conclusions.\cite{Eyring35_107}. This motivates incorporating higher-accuracy data into training.

In reality, more accurate classical labels are difficult to obtain, especially in strongly correlated systems where several electronic configurations become nearly degenerate and single-reference methods, such as coupled cluster, lose reliability.\cite{bauer20_12685} Quantum processing units (QPUs) offer a complementary capability, namely, the preparation of (strongly) correlated states that are otherwise prohibitively expensive to represent classically.\cite{cao19_10856,mcardle20_015003,huggins22_416,zhao26_033061} Energies computed on quantum hardware with variational quantum eigensolver (VQE) and the quantum-selected configuration interaction have begun to enter interatomic potentials, first for hydrogen and, more recently, through fine tuning of pretrained models.\cite{Schuhmacher22_115321,Do26_21536} Recent studies have shown separately that energies obtained from QPUs can alter free energy profiles predicted by machine-learned interatomic potentials and that classically generated multireference data can support reactive MLFFs and kinetic predictions.\cite{Do26_21536,Seal25_e2513693122}

We focus on the quantum-classical auxiliary-field quantum Monte Carlo (QC-AFQMC)\cite{huggins22_416} algorithm for quantum data generation. In QC-AFQMC, a trial state is prepared on the quantum computer and its classical shadows are measured. Then a classical computer uses these measurements to guide the imaginary time propagation and energy predictions\cite{huggins22_416,huang24_043063, zhao26_033061,Provazza26_08129,Jiang26_08151}. This division of labor makes QC-AFQMC a highly efficient candidate for near-term and early fault-tolerant quantum simulations.\cite{nappi26_19239} Compared with algorithms like VQE, QC-AFQMC offers greater measurement efficiency while capturing both strong and weak electronic correlation. 

One additional difficulty needs to be tackled for quantum data to be incorporated in MLFF training. Compared with classical computers, the energy data generation throughput on quantum computers are low and nuclear force data are difficult to obtain.\cite{reiher17_7555,cao19_10856,mcardle20_015003,OBrien22_043210,Goings25_12573} Even with QC-AFQMC, it could take a few hours to generate one energy point with the most efficient algorithm\cite{zhao03103_2026, Provazza26_08129},  while predicted rates and product yields require millions of energy and force evaluations over thermally sampled configurations.\cite{Clark26_04798} Additionally, it is also unnecessary to use a quantum computer to model weakly correlated systems. Therefore, a more resource-efficient approach is to construct a dataset using predominantly DFT labels, focus high-accuracy quantum calculations on the most informative, strongly correlated configurations, and use MLFFs to transfer the resulting information across timescales and system sizes. 

The dataset with different level of accuracies motivates a multifidelity treatment in which abundant lower cost, lower accuracy calculations provide coverage and derivatives, while a smaller set of high accuracy energies, including those informed by QPU measurements, corrects the target surface. Multifidelity and transfer learning have already brought force fields toward coupled cluster or quantum Monte Carlo accuracy for organic molecules, liquid water, and gas phase reactions.\cite{Smith19_2903,Daru22_226001,Chen23_4510,Messerly25_035066,Allen26_7286}

\begin{figure*}[t]
\centering
\includegraphics[width=\textwidth]{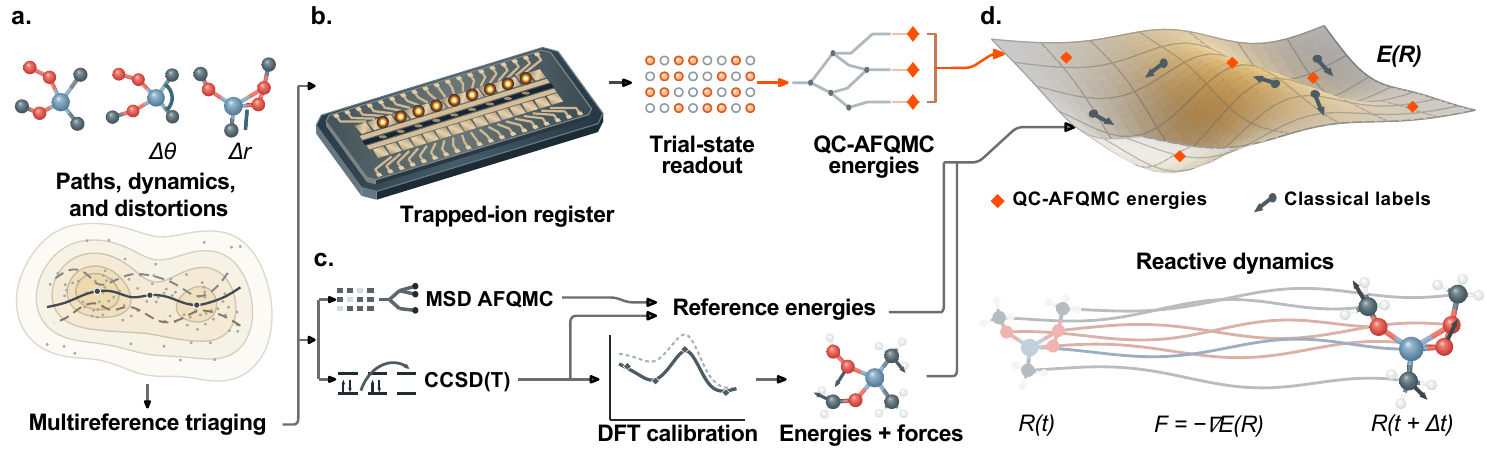}
\caption{Workflow connecting targeted quantum simulation data to reactive molecular simulation. (a) TMA--ozone configurations are sampled and triaged. (b) Trapped-ion measurements provide trial-state data for selected QC-AFQMC energies. (c) UHF CCSD(T) and MSD AFQMC supply classical reference energies, while calibrated DFT supplies dense energies and forces. (d) Dense DFT data and sparse high fidelity energies, including targeted quantum simulation data, train a multifidelity MLFF for classical deployment.}
\label{fig:workflow}
\end{figure*}

In this work, we train a multifidelity MLFF on dense DFT data and on a sparse set of high-accuracy energies that includes QC-AFQMC energies that use trial states prepared with 16 qubits on an IonQ Forte Enterprise trapped-ion QPU, and we use the resulting classical model to compute reaction free energies. We use enhanced sampling molecular dynamics simulations at finite temperature to test whether the combined high fidelity dataset produces a statistically resolved change in free energies and reaction rates. The trained model thereby extends targeted QPU reference data across the tens of billions of energy and force evaluations required by these simulations. Figure~\ref{fig:workflow} summarizes the complete workflow, from configuration sampling and selective reference generation to multifidelity training and classical deployment.

We demonstrate this approach with a reaction relevant for atomic layer deposition (ALD). ALD is used throughout semiconductor manufacturing to form conformal films with atomic scale thickness control.\cite{George10_111,Kessels25_66} Applications include dielectric and passivation layers for electronic devices and blocking oxides in memory capacitors.\cite{Cheng14_11834,Wilk01_5243,Hoex06_042112,Nikolaou13_5} We consider the gas phase oxidation of trimethylaluminum (TMA) by ozone, a precursor--oxidant pair used for alumina deposition in these device contexts.\cite{Cheng14_11834,Nikolaou13_5,Kim02_6739,Elliott06_3764} The resulting molecular network is a controlled model of precursor chemistry relevant to the process, rather than a complete description of surface growth. The system is challenging for electronic structure theory because ozone has partial biradical character and is commonly described with multireference methods.\cite{Miliordos14_2808,Kalemos08_054312} Hydrogen transfer and carbon--oxygen bond formation proceed from a common intermediate to distinct oxygenated products. A previous DFT study has characterized these competing elementary steps and their associated reaction barriers.\cite{Kayanuma21_26282} Their relative kinetics therefore provide a sensitive test of whether sparse high accuracy energies alter a chemically meaningful prediction.

To this end, we first identify the configurations where higher accuracy labels are most informative using multireference diagnostics. We next use unrestricted coupled cluster (UHF CCSD(T)) energies both to calibrate the density functional that generates dense energies and forces and as high fidelity labels together with QC-AFQMC and classical multireference energies. Finally, we combine these data in a multifidelity MLFF and test whether the high fidelity labels change the predicted activation free energies. Relative to the DFT trained MLFF, the multifidelity model lowers the methyl transfer barrier from 10.65 to 9.16\,kcal\,mol$^{-1}$ and raises the hydrogen transfer barrier from 17.81 to 25.04\,kcal\,mol$^{-1}$. At 500\,K, these changes correspond to relative rate factors of 4.51 and $6.98\times10^{-4}$, respectively.  Beyond these specific barrier changes, the workflow connects sparse, high-accuracy electronic-structure calculations with the extensive sampling required to predict reaction behavior. It provides a practical framework in which quantum resources supply targeted reference data, while classical MLFF simulations translate that information into predictions across configurations and timescales.

\section{Results}

\subsection{A reactive benchmark probes competing ozone chemistry}
\label{sec:reactions}

TMA is a common precursor for alumina growth, and ozone is a reactive, hydrogen free oxidant. In situ measurements identify methoxy, formate, carbonate and hydroxyl surface species after ozone exposure, together with methane, carbon dioxide and water among the gas phase products.\cite{George10_111,Puurunen05_121301,Goldstein08_19530,Rose10_347,Rai10_13732,Rai12_350} The distribution of oxygenated carbon and hydroxyl groups determines the chemical environment presented to the next precursor pulse.

The molecular reaction network reported for TMA and ozone forms the dimethylaluminum methoxide dioxygen complex $\mathrm{Al(CH_3)_2(OCH_3)(O_2)}$, denoted I2a1 in the notation of Kayanuma et al.\cite{Kayanuma21_26282} This intermediate can release dioxygen or proceed through several subsequent reactions, and is therefore a branching point of the network. We focus on the two low barrier elementary steps starting from I2a1 that lead to distinct oxygenated products (highlighted in Figure~\ref{fig:reaction-network}a).

Hydrogen transfer from methoxide produces the hydroperoxide bearing complex I3c1, $\mathrm{Al(CH_3)_2(OCH_2)(O_2H)}$, while carbon oxygen bond formation consumes an aluminum bound methyl ligand and forms the methylperoxide complex I3d1, $\mathrm{Al(CH_3)(OCH_3)(O_2CH_3)}$. DFT simulations have reported a small separation between the associated reaction barriers, which makes this branch sensitive to changes in relative transition state energies. We therefore apply the multifidelity workflow described here to evaluate activation free energies and elementary rate constants for these competing elementary steps. 

\subsection{Configuration triaging concentrates high level labels}
\label{sec:referencedata}

\begin{figure}[t]
\centering
\includegraphics[width=\columnwidth]{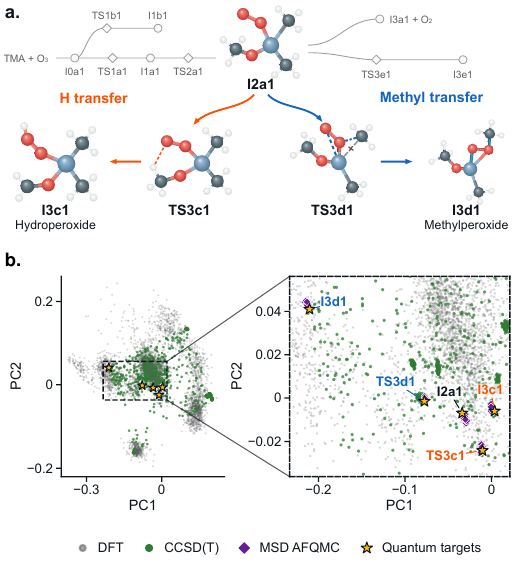}
\caption{Reaction network and reference data coverage. (a) TMA--ozone reaction network and competing hydrogen transfer and methyl transfer branches from I2a1. Structure labels follow Kayanuma et al.\cite{Kayanuma21_26282}. (b) Configuration pool projected onto the first two SOAP principal components (PC1 and PC2), with CCSD(T), MSD AFQMC and quantum targets highlighted.}
\label{fig:reaction-network}
\end{figure}

Within the workflow summarized in Figure~\ref{fig:workflow}, candidate configurations are generated around stationary points, reaction paths, and finite temperature trajectories. Smooth overlap of atomic positions (SOAP) descriptors provide a common structural representation, and farthest point sampling in the full SOAP feature space removes redundant configurations while retaining coverage of the reaction domain.\cite{Bartok13_184115,Laakso23_234802} Figure~\ref{fig:reaction-network}b projects the sampled configurations onto the first two principal components of the SOAP representation and shows the relative positions of configurations triaged for CCSD(T), multi-Slater determinant (MSD) AFQMC, and quantum simulation.

We triage configurations for reference calculations using two separate electronic structure diagnostics. Within the local region of the structures involved in the two elementary steps that we focus on, the configuration with the largest fraction of the CCSD(T) correlation energy contributed by perturbative triples defines the quantum circuit and QC-AFQMC trial. The classical MSD AFQMC subset is selected independently using the fractional occupation number $N_{\mathrm{FOD}}$.\cite{Grimme15_12308} Definitions and complete selection rules are given in Methods and Supplementary Note~1. Structures outside the AFQMC subsets are assigned to UHF CCSD(T), and they span the broader reaction network shown in Figure~\ref{fig:reaction-network}a. These energies serve two roles: they calibrate a system specific density functional that is then held fixed and applied to the full configuration pool, and they enter the high fidelity training set together with the MSD AFQMC and QC-AFQMC energies. The high fidelity subset is nested within the calibrated DFT domain so that the sparse labels correct an already covered surface rather than defining its geometry alone. Quantum resources are therefore required only for offline reference calculations, while force field evaluation and molecular simulation remain entirely classical.

\subsection{Coupled-cluster calibrated density functional supplies dense labels}
\label{sec:calibration-results}

For systems that are predominantly single reference in character, CCSD(T) is widely regarded as the gold standard of electronic structure theory.\cite{headgordon89_479,Bartlett07_291} Its direct use for generating MLFF training data is nevertheless limited by the required computational throughput and its formal $\mathcal{O}(N^7)$ scaling with system size and the cost of evaluating gradients. Specifically, we calibrate a density functional against a modest number of CCSD(T) single-point energies and then use the calibrated functional to generate the dense energy and force labels required for MLFF training. Related calibration strategies have previously been shown to improve free energy predictions.\cite{Li26_e2529120123}

In the current workflow, the low fidelity method is a system specific $\omega$B97M functional with D3(BJ) dispersion calibrated against UHF CCSD(T) energies in the def2-TZVP basis. We use an unrestricted rather than restricted Hartree--Fock reference because bond stretching and bond formation can introduce open shell character that cannot be represented by a restricted determinant. Allowing spin symmetry breaking therefore provides a more appropriate single reference description for many reactive configurations, consistent with recent high throughput UHF CCSD(T) dataset generation for reactive machine learned potentials.\cite{Allen26_7286} Configurations for which the single reference description becomes most unreliable are instead assigned to AFQMC. Calibration lowers the test MAE from 1.4 to 1.0\,kcal\,mol$^{-1}$, while the remaining error is mainly a systematic offset between transition state structures and the reactant and product structures. The complete fitting protocol and error breakdowns are provided in Methods and Supplementary Note~2.

The calibrated functional provides dense low fidelity energies and analytic forces for 28,112 candidate configurations. After electronic structure and dataset qualification, 23,744 configurations are admitted and divided into fixed training, validation, and test partitions containing 18,978, 2,383, and 2,383 configurations, respectively. Dense energies and forces are evaluated on the lowest converged Kohn–Sham solution identified from restricted and broken symmetry unrestricted solutions, with neighboring density restarts used to maintain continuity. The low fidelity data supply analytic forces throughout the dense configuration set, which constrain the local shape of the energy surface, while sparse high fidelity energies are then used to correct the remaining functional error.

\subsection{Sparse high fidelity energies guide multifidelity training}
\label{sec:multifidelity-results}

\begin{figure*}[t]
\centering
\includegraphics[width=\textwidth]{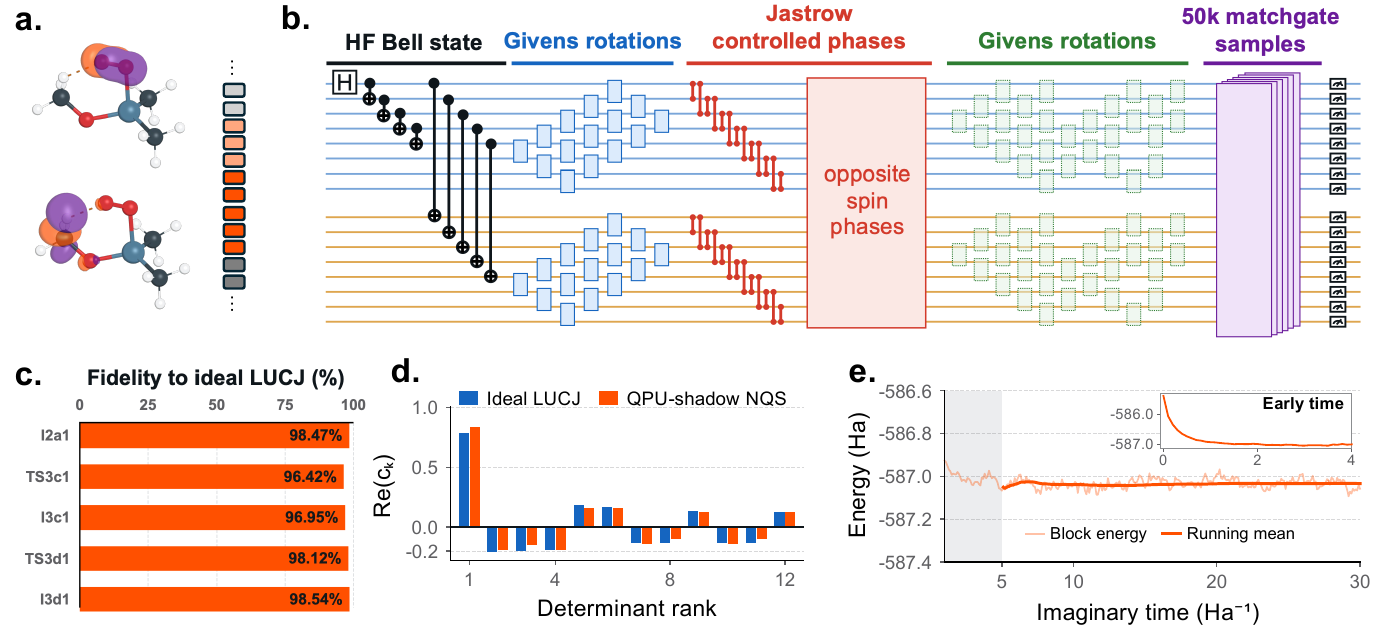}
\caption{Quantum trial construction and NQS-AFQMC propagation. (a) Representative CASSCF-optimized orbitals from the I2a1 $(10e,8o)$ active space. (b) Bell-assisted local unitary cluster Jastrow (LUCJ) circuit and matchgate measurements used to generate 50,000 QPU shadows per structure using 16 qubits on IonQ's Forte Enterprise quantum computer. The second Givens rotation layer (green dashed rectangles) is applied classically during AFQMC overlap evaluation. (c) Fidelities of NQS trials trained on QPU shadows to the ideal LUCJ states. (d) Leading TS3d1 determinant coefficients for the ideal LUCJ (blue) and QPU-trained NQS (orange) trials. (e) TS3d1 QPU NQS-AFQMC block energies (light orange) and running mean after the discarded initial interval (dark orange). The inset shows the early imaginary time evolution.}
\label{fig:lucj-circuit}
\end{figure*}

Because the QC-AFQMC energies compare structures spanning two competing product channels, the trial states are chosen to describe a common chemically relevant orbital subspace throughout the highlighted reaction region. We define a balanced $(10e,8o)$ reference space at I2a1 and transport this predefined subspace to TS3c1, I3c1, TS3d1 and I3d1 using the WASP method.\cite{Seal25_e2513693122} The eight active spatial molecular orbitals are selected from O 2p, Al valence and reactive C/H valence character, optimized using constrained CASSCF and represented in the physical orbital frame. Two are shown in Fig.~\ref{fig:lucj-circuit}a. The remaining 54 electrons occupy 27 inactive doubly occupied orbitals, while the full AFQMC propagation retains all 64 electrons in the 277 spatial orbital def2-TZVP molecular basis. This construction keeps the definition of the quantum problem comparable across the hydrogen transfer and carbon oxygen bond formation pathways. Classical MSD AFQMC energies are obtained using classically constructed multi-Slater determinant CASCI trials, as detailed in Supplementary Note~4.

To represent correlation within the active space, we use the local unitary cluster Jastrow (LUCJ) ansatz introduced by Motta \textit{et al}.\cite{Motta23_11213} The ansatz alternates orbital rotations with local Jastrow interactions, providing a compact representation of correlated electronic states with a circuit structure suited to quantum hardware. We implement a Bell assisted compact form in which Givens rotations transform the orbital basis and controlled phase gates apply the Jastrow correlations (Fig.~\ref{fig:lucj-circuit}b). The second orbital rotation is transferred to the classical overlap evaluation, which shortens the quantum circuit while preserving the physical trial state used by AFQMC. We execute the circuit on a 16-qubit register of an IonQ Forte Enterprise trapped-ion QPU and measure the prepared state in randomized matchgate bases to obtain the 50,000 QPU shadows used to train a neural-quantum state (NQS) representation of the wave function.~\cite{Provazza26_08129,Jiang26_08151}

The NQS trained from measured QPU shadows recovers fidelities between 96.42\% and 98.54\% across the five structures (Fig.~\ref{fig:lucj-circuit}c), demonstrating strong recovery of the intended trial states along both reaction branches. The trained NQSs reproduce the relative signs and magnitudes of the LUCJ coefficients in the chosen physical active orbital basis. The leading 12 coefficients (out of 3,136 total) for TS3d1 are shown in Fig.~\ref{fig:lucj-circuit}d. Because determinant sparsity depends on the orbital basis, the breadth of this expansion is not by itself a diagnostic of strong correlation. A matched CASCI analysis instead reveals structure dependent multiconfigurational character within the selected active space. The departure of the frontier natural occupations from 2 and 0 is largest for TS3d1 (1.60 and 0.40), while the corresponding occupations for I3c1 remain close to 2 and 0 (1.98 and 0.02). Moreover, the ideal LUCJ and QPU trained NQS are approximate trial states rather than exact ground states or projected AFQMC wave functions. Figure~\ref{fig:lucj-circuit}e shows the corresponding energy during QPU NQS-AFQMC propagation. Details on the orbital frame, NQS architecture, training and state character diagnostics are given in Supplementary Note~4.

\subsection{Multifidelity learning impacts reaction free energy landscapes}
\label{sec:application-results}

The multifidelity model that we utilize here is able to learn from both low fidelity and high fidelity datasets without treating them as observations of the same energy surface. The production fit uses the 18,978 low fidelity training configurations with energies and forces from the calibrated functional. These are combined with 941 high fidelity energy labels that are obtained from a combination of 896 UHF CCSD(T), 40 MSD AFQMC and 5 QC-AFQMC energies. Training on the high fidelity energies alone would leave the derivatives poorly represented. We therefore use multifidelity training of the MACE model\cite{Batatia22_11423} to optimize one shared equivariant representation with a separate energy head for each fidelity.\cite{Messerly25_035066}

On the 117 high fidelity labels withheld from fitting and model selection, the weighted relative energy mean absolute error decreases from 17.6\,kcal\,mol$^{-1}$ for the original MACE model to 6.1\,kcal\,mol$^{-1}$ after training on the calibrated DFT labels and to 3.5\,kcal\,mol$^{-1}$ after multifidelity training. The multifidelity result corresponds to a reduction in mean absolute error of 43.1\% relative to the calibrated DFT MLFF and 80.4\% relative to the original MACE model. The complete error decomposition is provided in Supplementary Note~5.

We use the multifidelity and DFT-trained MLFFs to determine how the quantum-containing high fidelity training data influences the finite temperature free energy landscape at 500 K. Free energy landscapes provide a compact representation of an otherwise high-dimensional distribution of configurations, but they do not generally constitute a unique description of the reaction. Their construction often relies on selection of a small set of collective variables that define both the coordinates used for visualization and the directions along which biases are applied to accelerate sampling. Although machine learning and data driven methods can be used to construct collective variables from simulation data,\cite{Sidky20_e1737742,Fu24_1774} we choose intuitive distances between reactive atoms for the methyl and hydrogen transfer branches and apply umbrella sampling along these coordinates. This choice provides a chemically interpretable view of the competing pathways and permits a consistent comparison of the free energy surfaces sampled by the two potentials. Nonetheless, the apparent basins, pathways, and barriers remain conditioned on this choice of projection and the resulting surfaces should therefore be interpreted as physically motivated, coordinate dependent descriptions of the sampled reaction landscape rather than unique representations of the complete free energy surface.

\begin{figure}[t]
\centering
\includegraphics[width=\columnwidth]{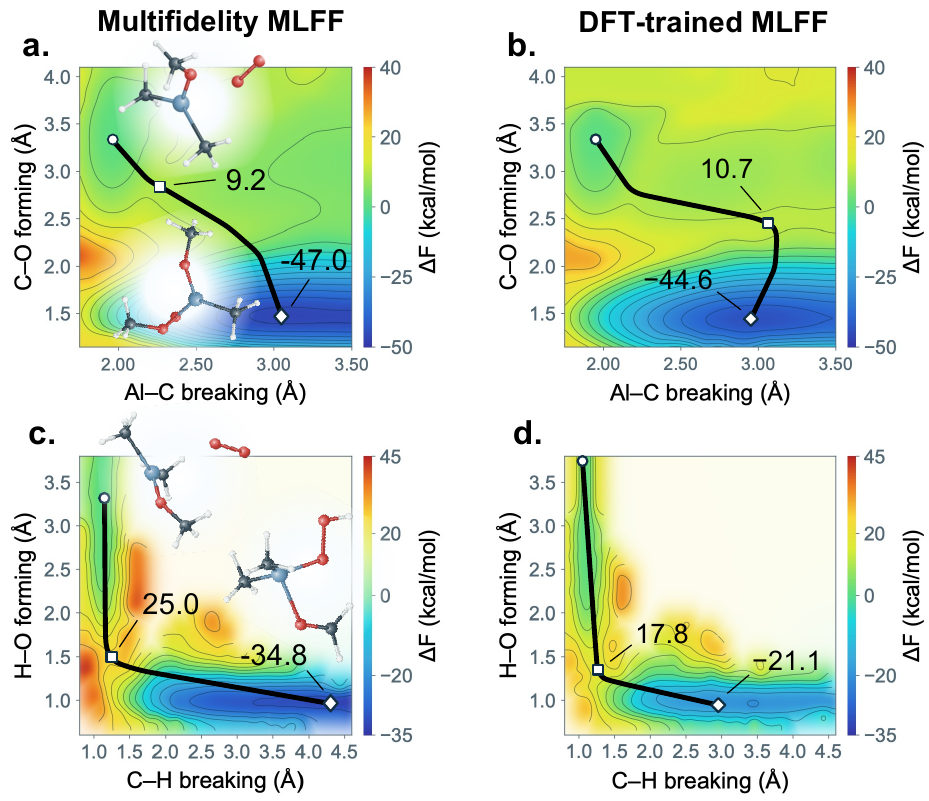}
\caption{Free energy surfaces and minimum free energy paths at 500\,K. Panels (a,c) use the high fidelity head of the multifidelity MLFF and panels (b,d) use the DFT trained MLFF. Methyl transfer (a,b) is projected onto the breaking Al--C and forming C--O distances, while hydrogen transfer (c,d) uses the breaking C--H and forming H--O distances. Black curves show the minimum free energy paths. Circles, squares and diamonds mark reactant, barrier and product locations, with annotations giving free energy differences relative to the reactant. White regions fall outside the sampled grid or lack statistical support.}
\label{fig:free-energy-results}
\end{figure}

Figure~\ref{fig:free-energy-results} compares the surfaces obtained with the multifidelity and DFT-trained MLFFs for the methyl and hydrogen transfer reaction steps. We first consider the methyl transfer branch in panels (a) and (b), which show the multifidelity and DFT-trained surfaces, respectively, as functions of the breaking Al--C and forming C--O distances. Within the supported region, the minimum free energy paths follow the coupled weakening of the Al--C bond and formation of the C--O bond toward the I3d1 basin. The qualitative features of the surfaces are largely preserved between the two models. This similarity is expected because both models are constrained by the same dense low fidelity energies and forces, which determine much of the overall shape and local curvature of the learned potential energy surface. Against this shared background, the sparse high fidelity data introduce targeted energetic shifts near the selected extrema. The multifidelity model lowers the methyl transfer barrier from 10.65 to 9.16\,kcal\,mol$^{-1}$ and changes the product free energy difference from $-44.56$ to $-46.99$\,kcal\,mol$^{-1}$ (Table~\ref{tab:projected-free-energy-results}).

The collective variables chosen here do not uniquely isolate the elementary steps of interest and can also resolve configurations associated with competing reaction channels. For example, the upper reactant region of the methyl transfer projection, at larger C--O separation, contains substantial weight from configurations in which O$_2$ dissociates from the aluminum complex. These configurations correspond to the competing dioxygen loss branch leading to I3a1 + O$_2$ in Figure~\ref{fig:reaction-network}a, which has been suggested to be nearly barrierless.~\cite{Kayanuma21_26282} The presence of this competing channel complicates the inference of an absolute methyl transfer rate from the two dimensional surface because probability can leave the nominal reactant region through dioxygen loss. Nonetheless, if identical dynamical prefactors and transmission coefficients are assumed, the difference between the barriers obtained with the two models corresponds to a methyl transfer rate that is 4.51 times larger for the multifidelity model than for the DFT trained model.

\begin{table}[H]
\centering
\caption{Free energy barriers, free energy differences and barrier derived relative rate factors at 500\,K.}
\label{tab:projected-free-energy-results}
\scriptsize
\begin{tabularx}{\columnwidth}{@{}>{\raggedright\arraybackslash}Xcc@{}}
\toprule
Quantity & Multifidelity MLFF & DFT trained MACE \\
\midrule
\multicolumn{3}{@{}l}{\textbf{Methyl transfer}} \\
Barrier (kcal\,mol$^{-1}$) & 9.16 & 10.65 \\
$\Delta F$ (kcal\,mol$^{-1}$) & $-46.99$ & $-44.56$ \\
Relative rate & 4.51 & 1.00 \\
\addlinespace
\multicolumn{3}{@{}l}{\textbf{Hydrogen transfer}} \\
Barrier (kcal\,mol$^{-1}$) & 25.04 & 17.81 \\
$\Delta F$ (kcal\,mol$^{-1}$) & $-34.83$ & $-21.14$ \\
Relative rate & $6.98\times10^{-4}$ & 1.00 \\
\bottomrule
\end{tabularx}
\end{table}

Panels (c) and (d) of Figure~\ref{fig:free-energy-results} show the hydrogen transfer surfaces as functions of the breaking C--H and forming H--O distances. Both models produce the same qualitative reaction sequence. The H--O distance first contracts while the C--H bond remains near its equilibrium length, after which C--H cleavage carries the system toward the I3c1 basin. Despite this common pathway, the high fidelity data change its energetics substantially. The multifidelity model raises the barrier from $17.81$ to $25.04$ kcal mol$^{-1}$ while lowering the product free energy from $-21.14$ to $-34.83$ kcal mol$^{-1}$. The hydrogen transfer product is therefore more thermodynamically stable on the multifidelity surface, but its formation is kinetically less accessible. Assuming equal dynamical prefactors and transmission coefficients, the $7.23$ kcal mol$^{-1}$ increase in the barrier corresponds to a multifidelity to DFT relative rate factor of $6.98\times10^{-4}$, or a reduction by a factor of approximately $1.4\times10^3$. Together with the smaller decrease in the methyl transfer barrier, this result shows that the high fidelity data introduce pathway dependent corrections rather than a uniform energetic shift.

\section{Discussion}

Our results show that a relatively modestly sized high fidelity dataset containing energies derived from QPU measurements can alter both model accuracy and finite temperature predictions. On the 117 high fidelity labels withheld from training and model selection, the relative energy mean absolute error decreases from $17.6$\,kcal\,mol$^{-1}$ for the original MACE model to $6.1$\,kcal\,mol$^{-1}$ after training on the calibrated DFT labels and to $3.5$\,kcal\,mol$^{-1}$ after multifidelity training. The corresponding changes in the free energy landscapes are pathway dependent. For methyl transfer, the multifidelity model lowers the barrier from $10.65$ to $9.16$\,kcal\,mol$^{-1}$ and produces a relative rate factor of $4.51$ under equal prefactor and transmission assumptions. For hydrogen transfer, it raises the barrier from $17.81$ to $25.04$\,kcal\,mol$^{-1}$ while stabilizing the product basin, producing a multifidelity to DFT relative rate factor of $6.98\times10^{-4}$. The opposing changes demonstrate that the high fidelity data do not produce a uniform energetic shift, but instead could reorganize the relative free energies of the transition and product regions after finite temperature sampling.

These predictions describe elementary steps originating from I2a1, which is itself an intermediate within the broader TMA--ozone reaction network. They should not be interpreted as the overall kinetics of the reaction between the separated precursors. The experimentally observed kinetics and product distributions depend on the population reaching I2a1, the rate limiting steps elsewhere in the network, competing channels such as dioxygen loss, and the rates of collisional or surface mediated energy relaxation. Moreover, the transient intermediates and pathway specific rate constants considered here are difficult to isolate experimentally. Direct validation of the individual barriers and relative rate factors is therefore challenging. The present results instead provide molecular predictions for selected branches of the network and quantify how those predictions change when the underlying potential is informed by a relatively modest, targeted set of multireference energy labels of the type that can be supplied by quantum simulation.

A central feature of this calculation is the separation between reference generation and molecular simulation. The QPU contributes information during offline electronic structure calculations, while the resulting high fidelity surface is deployed as a fully classical MLFF. The shared atomic representation transfers targeted high fidelity information across the larger configuration space constrained by dense DFT energies and forces. Once trained, the model supplies the tens of billions of energy and force evaluations required for enhanced sampling without further calls to the QPU. This separation allows quantum hardware to influence finite temperature observables at evaluation counts and timescales far beyond those accessible through direct quantum calculation.

The portion of the present high fidelity dataset derived from QPU measurements remains sparse and is supplemented by UHF CCSD(T) and classical MSD AFQMC energies. Improvements in circuit fidelity, device width, measurement throughput, and hardware availability should permit QC-AFQMC calculations for more configurations and larger active spaces. These advances could progressively replace the MSD AFQMC and UHF CCSD(T) components of the high fidelity dataset, such that the reference energies used to train the high fidelity head are ultimately obtained predominantly from QC-AFQMC calculations informed by QPU measurements. Larger active spaces would reduce the electronic structure information that must be represented through the surrounding classical approximation, while increased throughput would improve coverage of the reactive configuration space. Dense classical energies and forces could continue to provide structural coverage and derivatives until comparable quantum derived force information becomes practical.

\section{Methods}

\subsection{Software and workflow}

The workflow uses QuantumATK Z-2026.12, PySCF 2.13.1 and GPU4PySCF 1.9.2.\cite{Smidstrup20_015901,Schneider2017_085007,pyscf,Li25_1459,Wu25_e70008} QuantumATK is used for configuration generation with foundation potentials, nudged elastic band calculations, multifidelity training and molecular dynamics. PySCF generates the UHF CCSD(T) references and AFQMC Hamiltonians, GPU4PySCF evaluates the calibrated DFT energies and analytic forces, and ipie is used for MSD AFQMC simulations.\cite{malone23_109,jiang24_162502} All electronic structure references use the def2-TZVP basis.

\subsection{Configuration generation, diversity selection, and reference calculation triaging}

The configuration pool is generated by nudged elastic band calculations, controlled displacements, and molecular dynamics starting from reference stationary configurations from Ref. ~\citenum{Kayanuma21_26282}. SOAP descriptors are evaluated for the configurations, and farthest point sampling is performed in the full descriptor space to establish a diverse dataset. 

We triage configurations for quantum circuit and classical multi-Slater determinant reference calculations using separate diagnostics. Within the local configuration ensemble surrounding each of the five focal reaction extrema, we rank structures according to the fraction of the CCSD(T) correlation energy recovered by the perturbative triples correction
\begin{equation}
\eta_{(T)}=100\times\frac{\left|E_{(T)}\right|}{\left|E_{\mathrm{corr}}^{\mathrm{CCSD}}+E_{(T)}\right|}.
\label{eq:triples-fraction}
\end{equation}
Here, $E_{(T)}$ is the perturbative triples correction and $E_{\mathrm{corr}}^{\mathrm{CCSD}}$ is the CCSD correlation energy. For each of the five reaction extrema that we focus on here, we select the locally deformed configuration with the largest value of $\eta_{(T)}$ as the QPU simulation target.

The classical MSD AFQMC set is selected independently using the fractional occupation number,
\begin{equation}
N_{\mathrm{FOD}}=\sum_i\min\left(n_i,2-n_i\right),
\label{eq:nfod}
\end{equation}
where $n_i$ are spatial orbital occupations. We evaluated fractional orbital occupations using finite-temperature restricted Kohn–Sham TPSS/def2-TZVP calculations at an electronic temperature of 5,000 K.\cite{Grimme15_12308} We then select the ten eligible structures with the largest $N_{\mathrm{FOD}}$ from each of the I2a1, TS3c1, I3c1, TS3d1 and I3d1 local configuration ensembles, giving a balanced set of 50 classical multi-Slater determinant AFQMC geometries. Additional computational details for the triaging diagnostics are provided in Supplementary Note~1. Structures outside of the AFQMC subset are assigned to UHF CCSD(T). These energies are used both for functional calibration and as energy-only high fidelity labels. MSD AFQMC and QC-AFQMC provide the remaining energy-only high fidelity labels.

\subsection{System specific density functional calibration and low-fidelity labeling}

We calibrate the canonical range separated hybrid meta generalized gradient approximation functional $\omega$B97M with the VV10 term replaced by a fixed D3(BJ) dispersion correction.\cite{Head-Gordon16_214110,Najibi18_5725,Grimme11_1456} The reference data contain 1,120 density fitted UHF CCSD(T)/def2-TZVP energies divided into 896 training, 112 validation and 112 test structures. We fit 13 of the 14 linear exchange and correlation coefficients, hold the leading opposite spin coefficient at its canonical value of 1, and retain the published D3(BJ) parameters. The range separation parameter and ridge strength are selected using the validation partition, giving $\omega=0.35$, and the final functional is evaluated once on the test partition. The calibration minimizes the squared relative energy error after eliminating composition dependent offsets and includes a ridge penalty that discourages departures from the canonical coefficients. The complete objective, prior widths, constraints and parameter scans are provided in Supplementary Note~2. All SCF calculations use the def2-TZVP basis with density fitting.\cite{Weigend05_3297,Weigend08_167}

Each structure of the dense, low-fidelity, dataset is first converged with restricted Kohn--Sham theory using the calibrated functional. An open shell candidate is then generated from a triplet calculation with one spin flipped. If the candidate is spin polarized and not more than 0.001\,Hartree above the restricted energy, a full unrestricted calculation is converged from it. Additional details on this procedure are described in Supplementary Note~3.

\subsection{Active space construction and QC-AFQMC reference energies}

The five quantum simulation targets share a balanced $(10e,8o)$ active space. We define the initial orbital subspace for I2a1, the common reactant for the two elementary steps, by selecting O 2p, Al valence and reactive C/H valence character and refining the eight spatial molecular orbitals with a constrained complete active space self consistent field calculation. The weighted active space protocol (WASP) then transports this reference subspace to the remaining target geometries by constructing geometry specific orbital guesses from the reference wave function while preserving orbital identity across configurations.\cite{Seal25_e2513693122} The full 64 electron trial contains 27 additional inactive doubly occupied spatial orbitals, and AFQMC propagates the complete 277 spatial orbital def2-TZVP Hamiltonian. This procedure establishes a consistent physical active orbital frame in which quantum trial states can be constructed and compared across both reaction branches.

Within each active space, we prepare a Bell assisted LUCJ trial on a 16-qubit register and execute it on an IonQ Forte Enterprise trapped-ion QPU, and collect 50,000 matchgate shadows. Following the shadow trained NQS formulation of Ref.~\citenum{Provazza26_08129}, these measurements train a symmetry constrained autoregressive transformer NQS with fixed $((N_\alpha,N_\beta)=(5,5)$, thereby avoiding repeated processing of the shadow data during AFQMC propagation. The training determinants are generated by projecting full space walkers from a preliminary phaseless AFQMC calculation into the active space and applying the outer orbital rotation layer from the LUCJ circuit classically.

The trained NQS then serves as the trial state for production phaseless AFQMC in the full orbital space. At each propagation step, stochastic NQS samples provide the trial walker overlap ratios, mixed one body density matrices, force biases, and local energies required by AFQMC.\cite{Provazza26_08129,xiao25_9587} Production calculations use 1,280 walkers, a time step of $0.005\,E_{\mathrm h}^{-1}$, and 800 NQS samples per walker. Complete propagation, Markov chain, population control, and stabilization settings are provided in Supplementary Note~4.

\subsection{Multifidelity force field training}

We construct the multifidelity MLFF in QuantumATK by jointly fine tuning a two-head MACE model initialized from MACE-MP-0 medium.\cite{Batatia22_11423,Batatia25_184110} The equivariant interaction layers are shared between the two fidelities and therefore learn a common representation of the sampled atomic environments. Separate readout heads map these features onto the calibrated DFT and high fidelity energy surfaces. This construction allows the dense DFT energies and forces to constrain the underlying representation while the sparse high fidelity energies modify the surface used for production simulations, as described in Supplementary Note~5.

Every training configuration carries a fidelity index, and its prediction is evaluated through the corresponding head. The calibrated DFT energies and forces enter through pointwise losses, while the high fidelity labels enter through relative energy differences formed only between configurations evaluated using the same electronic structure method and having the same stoichiometry. The complete loss definition, weights, pair sampling procedure and reference anchors used for validation and testing are provided in Supplementary Note~5.

\subsection{Free energy and relative rate analysis}
We sample conformations in the canonical ensemble at 500\,K using fixed two-dimensional harmonic umbrellas. Hydrogen transfer is resolved using the forming H--O and breaking C--H distances, while methyl transfer is resolved using the forming C--O and breaking Al--C distances. The biased ensembles are combined using the multistate Bennett acceptance ratio to obtain a free energy surface for each model and pathway.\cite{Shirts08_124105} Complete restraint definitions, simulation settings, the reweighting procedure and statistical criteria are provided in Supplementary Note~6.

For model $X$, the free energy surface, or potential of mean force, is defined by projecting the configurational Boltzmann distribution onto the collective variable $\boldsymbol{\xi}(\mathbf R)$,
\begin{equation}
\begin{aligned}
P_X(\mathbf s;T)&\propto\int d\mathbf R\,
\exp\!\left\{-\beta\left[U_X(\mathbf R)+V_{\mathrm{fb}}(\mathbf R)\right]\right\}\\
&\quad\times\delta^{(d)}\!\left[\mathbf s-\boldsymbol{\xi}(\mathbf R)\right],
\end{aligned}
\label{eq:collective_variable_probability}
\end{equation}
and extracting the free energy as
\begin{equation}
A_X(\mathbf s;T)=-k_{\mathrm B}T\ln P_X(\mathbf s;T)+C_X,
\label{eq:free_energy_profile}
\end{equation}
where $\mathbf R$ is the nuclear configuration, $\mathbf s$ is a specified value of the $d$ dimensional collective variable, $\beta=(k_{\mathrm B}T)^{-1}$ and $C_X$ is an additive constant that cancels in the physically meaningful free energy differences. Here, $U_X(\mathbf R)$ is the energy returned by model $X$ and $V_{\mathrm{fb}}(\mathbf R)$ is the common flat bottom potential. The index $X$ denotes the pretrained MACE potential, the model trained on DFT data or the high fidelity head of the multifidelity model.

For each pathway, we determine a minimum free energy path through the two-dimensional surface. The barrier $\Delta A_{X,i}^{\ddagger}$ is the largest free energy along this path relative to the supported reactant minimum for pathway $i$. The corresponding product free energy difference is evaluated between the product and reactant minima. These quantities depend on the chosen collective variables and the sampled branch of the reaction network. For each model and pathway, we select the supported bin of lowest free energy in each predefined basin region before the path search.

Transition state theory then provides a rate estimate as\cite{Eyring35_107,Truhlar96_12771,Novikov18_29503}
\begin{equation}
k_{X,i}^{\mathrm{TST}}(T)=\frac{k_{\mathrm{B}}T}{h}\exp\left[-\frac{\Delta A_{X,i}^{\ddagger}(T)}{k_{\mathrm B}T}\right],
\label{eq:eyring_rate}
\end{equation}
where $k_{\mathrm{B}}$ is the Boltzmann constant and $h$ is Planck's constant.
We evaluate ratios of the resulting rates between models under the assumption that the dynamical prefactors and transmission coefficients are equal.

\bibliographystyle{naturemag}
\bibliography{Journal_Short_Name,ionq}

@string{ APL = "Appl. Phys. Lett." }

@string{ ACIE = "Angew. Chem. Int. Ed." }

@string{ AIPA = "AIP Adv." }

@string{ ACSO = "ACS Omega" }

@string{ ACSAMI = "ACS Appl. Mater. Interfaces" }

@string{ CM = "Chem. Mater." }

@string{ CR = "Chem. Rev." }

@string{ CPL = "Chem. Phys. Lett." }

@string{ JAP = "J. Appl. Phys." }

@string{ JCC = "J. Comput. Chem." }

@string{ JCP = "J. Chem. Phys." }

@string{ JPC = "J. Phys. Chem." }

@string{ JACS = "J. Am. Chem. Soc." }

@string{ JCTC = "J. Chem. Theory Comput." }

@string{ JPCA = "J. Phys. Chem. A" }

@string{ JPCC = "J. Phys. Chem. C" }

@string{ JPCL = "J. Phys. Chem. Lett." }

@string{ JPCM = "J. Phys.--Condens. Mat." }

@string{ L = "Langmuir" }

@string{ MA = "Microchim. Acta" }

@string{ MP = "Mol. Phys." }

@string{ MLST = "Mach. Learn.: Sci. Technol."}

@string{ N = "Nature" }

@string{ NCS = "Nat. Comput. Sci." }

@string{ NCOMM = "Nat. Commun." }

@string{ NRMP = "Nat. Rev. Methods Primers" }

@string{ PRB = "Phys. Rev. B" }

@string{ PRL = "Phys. Rev. Lett." }

@string{ PRR = "Phys. Rev. Research"}

@string{ PCCP = "Phys. Chem. Chem. Phys." }

@string{ PNAS = "Proc. Natl. Acad. Sci. U.S.A." }

@string{ RMP = "Rev. Mod. Phys." }

@string{ S = "Science" }

@string{ SDATA = "Sci. Data" }

@string{ NIPS = "Adv. Neural Inf. Process. Syst." }

@string{ TSF = "Thin Solid Films" }

@string{ WCMS = "WIREs Comput. Mol. Sci." }

@string{ KIMR = "KIM Review" }

@string{ MSMSE = "Modell. Simul. Mater. Sci. Eng." }

@string{ SOFTX = "SoftwareX" }

@string{ CS = "Chem. Sci."}

@article{Head-Gordon16_214110,
  author = {N. Mardirossian and M. Head-Gordon},
  title = {{$\omega$B97M-V: A Combinatorially Optimized, Range-Separated Hybrid, Meta-GGA Density Functional with VV10 Nonlocal Correlation}},
  journal = JCP,
  volume = {144},
  pages = {214110},
  year = {2016},
  doi = {10.1063/1.4952647},
}

@article{pyscf,
  author = {Q. Sun and T. C. Berkelbach and N. S. Blunt and G. H. Booth and S. Guo and Z. Li and J. Liu and J. D. McClain and E. R. Sayfutyarova and S. Sharma and S. Wouters and G. K.-L. Chan},
  title = {{PySCF: The Python-Based Simulations of Chemistry Framework}},
  journal = WCMS,
  volume = {8},
  number = {1},
  pages = {e1340},
  year = {2018},
  doi = {10.1002/wcms.1340},
}

@article{headgordon89_479,
  author = {K. Raghavachari and G. W. Trucks and J. A. Pople and M. Head-Gordon},
  title = {{A Fifth-Order Perturbation Comparison of Electron Correlation Theories}},
  journal = CPL,
  volume = {157},
  pages = {479--483},
  year = {1989},
  doi = {10.1016/S0009-2614(89)87395-6},
}

@article{Bartlett07_291,
  author = {R. J. Bartlett and M. Musia{\l}},
  title = {{Coupled-Cluster Theory in Quantum Chemistry}},
  journal = RMP,
  volume = {79},
  number = {1},
  pages = {291--352},
  year = {2007},
  doi = {10.1103/RevModPhys.79.291},
}

@article{Motta23_11213,
  author = {M. Motta and K. J. Sung and K. B. Whaley and M. Head-Gordon and J. Shee},
  title = {{Bridging Physical Intuition and Hardware Efficiency for Correlated Electronic States: the Local Unitary Cluster Jastrow Ansatz for Electronic Structure}},
  journal = CS,
  volume = {14},
  pages = {11213},
  year = {2023},
  doi = {10.1039/D3SC02516K},
}

@article{reiher17_7555,
  author = {M. Reiher and N. Wiebe and K. M. Svore and D. Wecker and M. Troyer},
  title = {{Elucidating Reaction Mechanisms on Quantum Computers}},
  journal = PNAS,
  volume = {114},
  number = {29},
  pages = {7555--7560},
  year = {2017},
  doi = {10.1073/pnas.1619152114},
}

@article{bauer20_12685,
  author = {B. Bauer and S. Bravyi and M. Motta and G. K-L. Chan},
  title = {{Quantum Algorithms for Quantum Chemistry and Quantum Materials Science}},
  journal = CR,
  volume = {120},
  number = {22},
  pages = {12685--12717},
  year = {2020},
  doi = {10.1021/acs.chemrev.9b00829},
}

@article{cao19_10856,
  author = {Y. Cao and J. Romero and J. P. Olson and M. Degroote and P. D. Johnson and M. Kieferov{\'a} and I. D. Kivlichan and T. Menke and B. Peropadre and N. P. D. Sawaya and S. Sim and L. Veis and A. Aspuru-Guzik},
  title = {{Quantum Chemistry in the Age of Quantum Computing}},
  journal = CR,
  volume = {119},
  number = {19},
  pages = {10856--10915},
  year = {2019},
  doi = {10.1021/acs.chemrev.8b00803},
}

@article{mcardle20_015003,
  author = {S. McArdle and S. Endo and A. Aspuru-Guzik and S. C. Benjamin and X. Yuan},
  title = {{Quantum Computational Chemistry}},
  journal = RMP,
  volume = {92},
  pages = {015003},
  year = {2020},
  doi = {10.1103/RevModPhys.92.015003},
}

@article{zhao26_033061,
  author = {L. Zhao and J. J. Goings and W. Aboumrad and A. Arrasmith and L. Calderin and S. Churchill and D. Gabay and T. Harvey-Brown and M. Hiles and M. Kaja and M. Keesan and K. Kulesz and A. Maksymov and M. Maruo and M. Mu{\~n}oz and B. Nijholt and R. Schiller and Y. de Sereville and A. Smidutz and F. Tripier and G. Yao and T. Zaveri and C. Collins and M. Roetteler and E. Epifanovsky and A. Kovyrshin and L. Tornberg and A. Broo and J. R. Hammond and Z. Chandani and P. Khalate and E. Kyoseva and Y.-T. Chen and E. M. Kessler and C. Y.-Y. Lin and G. Ramu and R. Shaffer and M. Brett and B. Huang and M. R. Hugues and T. Y. Takeshita},
  title = {{Quantum-Classical Auxiliary Field Quantum Monte Carlo with Matchgate Shadows on Trapped Ion Quantum Computers}},
  journal = PRR,
  volume = {8},
  pages = {033061},
  year = {2026},
  doi = {10.1103/n1tf-8kr7},
}

@article{nappi26_19239,
  title={{Quantum-Classical Auxiliary-Field Quantum Monte Carlo at the Edge of Practicability}},
  author={F. Nappi and M. Kiser and F. {\v{S}}imkovic IV},
  journal = {arXiv preprint},
  year={2026},
  eprint={2606.19239},
  archivePrefix={arXiv},
  primaryClass={quant-ph},
  url={https://arxiv.org/abs/2606.19239},
  doi={10.48550/arXiv.2606.19239},
}

@article{zhao03103_2026,
  author = {L. Zhao and J. Goings and E. Epifanovsky and M. Roetteler},
  title = {{Orbital-Rotation Shadow Tomography Reduces the Classical Cost of Quantum-Classical Auxiliary-Field Quantum Monte Carlo}},
  journal = {arXiv preprint},
  year={2026},
  eprint = {2610.03103},
  archivePrefix = {arXiv},
  primaryClass = {quant-ph},
}

@article{huggins22_416,
  author = {W. J. Huggins and B. A. O'Gorman and N. C. Rubin and D. R. Reichman and R. Babbush and J. Lee},
  title = {{Unbiasing Fermionic Quantum Monte Carlo with a Quantum Computer}},
  journal = N,
  volume = {603},
  number = {7901},
  pages = {416--420},
  year = {2022},
  doi = {10.1038/s41586-021-04351-z},
}

@article{huang24_043063,
  author = {B. Huang and Y-T. Chen and B. Gupt and M. Suchara and A. Tran and S. McArdle and G. Galli},
  title = {{Evaluating a Quantum-Classical Quantum Monte Carlo Algorithm with Matchgate Shadows}},
  journal = PRR,
  volume = {6},
  pages = {043063},
  year = {2024},
}

@article{wan23_629,
  author = {K. Wan and W. J. Huggins and J. Lee and R. Babbush},
  title = {{Matchgate Shadows for Fermionic Quantum Simulation}},
  journal = CMP,
  volume = {404},
  number = {2},
  pages = {629--700},
  year = {2023},
  doi = {10.1007/s00220-023-04844-0},
}

@article{Chen22_718,
  title = {{A Universal Graph Deep Learning Interatomic Potential for the Periodic Table}},
  author = {C. Chen and S. P. Ong},
  journal = NCS,
  volume = {2},
  pages = {718--728},
  year = {2022},
  doi = {10.1038/s43588-022-00349-3},
}

@article{Do26_21536,
  title = {{From Sparse Quantum-Computing Data to Atomistic Simulation with Universal Machine-Learning Interatomic Potentials}},
  author = {T. M. Do and Y. Yoshida and K. Ishihara and W. Mizukami},
  journal = {Preprint at https://doi.org/10.48550/arXiv.2609.21536},
  year = {2026},
  doi = {10.48550/arXiv.2609.21536},
}

@article{Duan20_6640,
  title = {{Semi-Supervised Machine Learning Enables the Robust Detection of Multireference Character at Low Cost}},
  author = {C. Duan and F. Liu and A. Nandy and H. J. Kulik},
  journal = JPCL,
  volume = {11},
  pages = {6640--6648},
  year = {2020},
  doi = {10.1021/acs.jpclett.0c02018},
}

@article{Eastman23_11,
  title = {{SPICE, A Dataset of Drug-Like Molecules and Peptides for Training Machine Learning Potentials}},
  author = {P. Eastman and P. K. Behara and D. L. Dotson and R. Galvelis and J. E. Herr and J. T. Horton and Y. Mao and J. D. Chodera and B. P. Pritchard and Y. Wang and G. De Fabritiis and T. E. Markland},
  journal = SDATA,
  volume = {10},
  pages = {11},
  year = {2023},
  doi = {10.1038/s41597-022-01882-6},
}

@article{Grimme11_1456,
  title = {{Effect of the Damping Function in Dispersion Corrected Density Functional Theory}},
  author = {S. Grimme and S. Ehrlich and L. Goerigk},
  journal = JCC,
  volume = {32},
  pages = {1456--1465},
  year = {2011},
  doi = {10.1002/jcc.21759},
}

@article{Kayanuma21_26282,
  title = {{Theoretical Study of the Mechanism for the Reaction of Trimethylaluminum with Ozone}},
  author = {M. Kayanuma and Y.-K. Choe and T. Hagiwara and N. Kameda and Y. Shimoi},
  journal = ACSO,
  volume = {6},
  pages = {26282--26292},
  year = {2021},
  doi = {10.1021/acsomega.1c03326},
}

@article{Novikov18_29503,
  title = {{Automated Calculation of Thermal Rate Coefficients Using Ring Polymer Molecular Dynamics and Machine-Learning Interatomic Potentials with Active Learning}},
  author = {I. S. Novikov and Y. V. Suleimanov and A. V. Shapeev},
  journal = PCCP,
  volume = {20},
  pages = {29503--29512},
  year = {2018},
  doi = {10.1039/C8CP06037A},
}

@article{Levine25_08762,
  title = {{The Open Molecules 2025 (OMol25) Dataset, Evaluations, and Models}},
  author = {D. S. Levine and M. Shuaibi and E. W. C. Spotte-Smith and M. G. Taylor and M. R. Hasyim and K. Michel and I. Batatia and G. Cs{\'a}nyi and M. Dzamba and P. Eastman and N. C. Frey and X. Fu and V. Gharakhanyan and A. S. Krishnapriyan and J. A. Rackers and S. Raja and A. Rizvi and A. S. Rosen and Z. Ulissi and S. Vargas and C. L. Zitnick and S. M. Blau and B. M. Wood},
  journal = {Preprint at https://doi.org/10.48550/arXiv.2505.08762},
  year = {2025},
  doi = {10.48550/arXiv.2505.08762},
}

@article{Clark26_04798,
  title = {{The Promise and Challenges of Quantum Computing Potential Energy Surfaces}},
  author = {B. Clark and L. K. Wagner and B. M. Rubenstein},
  journal = KIMR,
  volume = {4},
  pages = {06},
  year = {2026},
  doi = {10.25950/5e99f6d5},
}

@article{Messerly25_035066,
  title = {{Multi-Fidelity Learning for Interatomic Potentials: Low-Level Forces and High-Level Energies Are All You Need}},
  author = {M. Messerly and S. Matin and A. E. A. Allen and B. Nebgen and K. Barros and J. S. Smith and N. Lubbers and R. Messerly},
  journal = MLST,
  volume = {6},
  pages = {035066},
  year = {2025},
  doi = {10.1088/2632-2153/ae040b},
}

@article{Najibi18_5725,
  title = {{The Nonlocal Kernel in van der Waals Density Functionals as an Additive Correction: An Extensive Analysis with Special Emphasis on the B97M-V and OmegaB97M-V Approaches}},
  author = {A. Najibi and L. Goerigk},
  journal = JCTC,
  volume = {14},
  pages = {5725--5738},
  year = {2018},
  doi = {10.1021/acs.jctc.8b00842},
}

@article{Schuhmacher22_115321,
  title = {{Extending the Reach of Quantum Computing for Materials Science with Machine Learning Potentials}},
  author = {J. Schuhmacher and G. Mazzola and F. Tacchino and O. Dmitriyeva and T. Bui and S. Huang and I. Tavernelli},
  journal = AIPA,
  volume = {12},
  pages = {115321},
  year = {2022},
  doi = {10.1063/5.0099469},
}

@article{Smidstrup20_015901,
  title = {{QuantumATK: An Integrated Platform of Electronic and Atomic-Scale Modelling Tools}},
  author = {S. Smidstrup and T. Markussen and P. Vancraeyveld and J. Wellendorff and J. Schneider and T. Gunst and B. Verstichel and D. Stradi and P. A. Khomyakov and U. G. Vej-Hansen and M.-E. Lee and S. T. Chill and F. Rasmussen and G. Penazzi and F. Corsetti and A. Ojanper{\"a} and K. Jensen and M. L. N. Palsgaard and U. Martinez and A. Blom and M. Brandbyge and K. Stokbro},
  journal = JPCM,
  volume = {32},
  pages = {015901},
  year = {2020},
  doi = {10.1088/1361-648X/ab4007},
}

@article{Smith19_2903,
  title = {{Approaching Coupled Cluster Accuracy with a General-Purpose Neural Network Potential Through Transfer Learning}},
  author = {J. S. Smith and B. T. Nebgen and R. Zubatyuk and N. Lubbers and C. Devereux and K. Barros and S. Tretiak and O. Isayev and A. E. Roitberg},
  journal = NCOMM,
  volume = {10},
  pages = {2903},
  year = {2019},
  doi = {10.1038/s41467-019-10827-4},
}

@article{Bartok13_184115,
  title = {{On Representing Chemical Environments}},
  author = {A. P. Bart{\'o}k and R. Kondor and G. Cs{\'a}nyi},
  journal = PRB,
  volume = {87},
  pages = {184115},
  year = {2013},
  doi = {10.1103/PhysRevB.87.184115},
}

@article{Batatia25_184110,
  title = {{A Foundation Model for Atomistic Materials Chemistry}},
  author = {I. Batatia and P. Benner and Y. Chiang and A. M. Elena and D. P. Kov{\'a}cs and J. Riebesell and X. R. Advincula and M. Asta and M. Avaylon and W. J. Baldwin and F. Berger and N. Bernstein and A. Bhowmik and F. Bigi and S. M. Blau and V. C\u{a}rare and M. Ceriotti and S. Chong and J. P. Darby and S. De and F. Della Pia and V. L. Deringer and R. Elijo{\v{s}}ius and Z. El-Machachi and E. Fako and F. Falcioni and A. C. Ferrari and J. L. A. Gardner and M. J. Gawkowski and A. Genreith-Schriever and J. George and R. E. A. Goodall and J. Grandel and C. P. Grey and P. Grigorev and S. Han and W. Handley and H. H. Heenen and K. Hermansson and C. H. Ho and S. Hofmann and C. Holm and J. Jaafar and K. S. Jakob and H. Jung and V. Kapil and A. D. Kaplan and N. Karimitari and J. R. Kermode and P. Kourtis and N. Kroupa and J. Kullgren and M. C. Kuner and D. Kuryla and G. Liepuoniute and C. Lin and J. T. Margraf and I.-B. Magd{\u{a}}u and A. Michaelides and J. H. Moore and A. A. Naik and S. P. Niblett and S. W. Norwood and N. O'Neill and C. Ortner and K. A. Persson and K. Reuter and A. S. Rosen and L. A. M. Rosset and L. L. Schaaf and C. Schran and B. X. Shi and E. Sivonxay and T. K. Stenczel and C. Sutton and V. Svahn and T. D. Swinburne and J. Tilly and C. van der Oord and S. Vargas and E. Varga-Umbrich and T. Vegge and M. Vondr{\'a}k and Y. Wang and W. C. Witt and T. Wolf and F. Zills and G. Cs{\'a}nyi},
  journal = JCP,
  volume = {163},
  pages = {184110},
  year = {2025},
  doi = {10.1063/5.0297006},
}

@article{Batzner22_2453,
  title = {{E(3)-Equivariant Graph Neural Networks for Data-Efficient and Accurate Interatomic Potentials}},
  author = {S. Batzner and A. Musaelian and L. Sun and M. Geiger and J. P. Mailoa and M. Kornbluth and N. Molinari and T. E. Smidt and B. Kozinsky},
  journal = NCOMM,
  volume = {13},
  pages = {2453},
  year = {2022},
  doi = {10.1038/s41467-022-29939-5},
}

@article{Grimme15_12308,
  title = {{A Practicable Real-Space Measure and Visualization of Static Electron-Correlation Effects}},
  author = {S. Grimme and A. Hansen},
  journal = ACIE,
  volume = {54},
  pages = {12308--12313},
  year = {2015},
  doi = {10.1002/anie.201501887},
}

@article{Laakso23_234802,
  title = {{Updates to the DScribe Library: New Descriptors and Derivatives}},
  author = {J. Laakso and L. Himanen and H. Homm and E. V. Morooka and M. O. J. J{\"a}ger and M. Todorovi{\'c} and P. Rinke},
  journal = JCP,
  volume = {158},
  pages = {234802},
  year = {2023},
  doi = {10.1063/5.0151031},
}

@article{Li26_e2529120123,
  title = {{Predictive Free Energy Simulations Through Hierarchical Distillation of Quantum Hamiltonians}},
  author = {C. Li and G. K.-L. Chan},
  journal = PNAS,
  volume = {123},
  pages = {e2529120123},
  year = {2026},
  doi = {10.1073/pnas.2529120123},
}

@article{Allen26_7286,
  title = {{Reactive Chemistry at the Unrestricted Coupled Cluster Level: High-Throughput Calculations for Training Machine Learning Potentials}},
  author = {A. E. A. Allen and R. Li and S. Matin and X. Zhang and B. Nebgen and N. Lubbers and J. S. Smith and R. Messerly and S. Tretiak and G. K.-L. Chan and K. Barros},
  journal = JCTC,
  volume = {22},
  pages = {7286--7296},
  year = {2026},
  doi = {10.1021/acs.jctc.6c00247},
}

@article{Nielsen99_568,
  title = {{Double-Substitution-Based Diagnostics for Coupled-Cluster and Moller-Plesset Perturbation Theory}},
  author = {I. M. B. Nielsen and C. L. Janssen},
  journal = CPL,
  volume = {310},
  pages = {568--576},
  year = {1999},
  doi = {10.1016/S0009-2614(99)00770-8},
}

@article{Goldstein08_19530,
  title = {{Al2O3 Atomic Layer Deposition with Trimethylaluminum and Ozone Studied by In Situ Transmission FTIR Spectroscopy and Quadrupole Mass Spectrometry}},
  author = {D. N. Goldstein and J. A. McCormick and S. M. George},
  journal = JPCC,
  volume = {112},
  pages = {19530--19539},
  year = {2008},
  doi = {10.1021/jp804296a},
}

@article{George10_111,
  title = {{Atomic Layer Deposition: An Overview}},
  author = {S. M. George},
  journal = CR,
  volume = {110},
  pages = {111--131},
  year = {2010},
  doi = {10.1021/cr900056b},
}

@article{Kessels25_66,
  title = {{Atomic Layer Deposition}},
  author = {E. Kessels and A. Devi and J.-S. Park and M. Ritala and A. Yanguas-Gil and C. Wiemer},
  journal = NRMP,
  volume = {5},
  pages = {66},
  year = {2025},
  doi = {10.1038/s43586-025-00435-6},
}

@article{Cheng14_11834,
  title = {{Atomic Layer Deposition of a High-$\kappa$ Dielectric on MoS$_2$ Using Trimethylaluminum and Ozone}},
  author = {L. Cheng and X. Qin and A. T. Lucero and A. Azcatl and J. Huang and R. M. Wallace and K. Cho and J. Kim},
  journal = ACSAMI,
  volume = {6},
  pages = {11834--11838},
  year = {2014},
  doi = {10.1021/am5032105},
}

@article{Nikolaou13_5,
  title = {{The Effect of Oxygen Source on Atomic Layer Deposited Al$_2$O$_3$ as Blocking Oxide in Metal/Aluminum Oxide/Nitride/Oxide/Silicon Memory Capacitors}},
  author = {N. Nikolaou and V. Ioannou-Sougleridis and P. Dimitrakis and P. Normand and D. Skarlatos and K. Giannakopoulos and K. Kukli and J. Niinist{\"o} and M. Ritala and M. Leskel{\"a}},
  journal = TSF,
  volume = {533},
  pages = {5--8},
  year = {2013},
  doi = {10.1016/j.tsf.2012.10.137},
}

@article{Puurunen05_121301,
  title = {{Surface Chemistry of Atomic Layer Deposition: A Case Study for the Trimethylaluminum/Water Process}},
  author = {R. L. Puurunen},
  journal = JAP,
  volume = {97},
  pages = {121301},
  year = {2005},
  doi = {10.1063/1.1940727},
}

@article{Kim02_6739,
  title = {{Improvement in Al2O3 Dielectric Behavior by Using Ozone as an Oxidant for the Atomic Layer Deposition Technique}},
  author = {J. B. Kim and D. R. Kwon and K. Chakrabarti and C. Lee and K. Y. Oh and J. H. Lee},
  journal = JAP,
  volume = {92},
  pages = {6739--6742},
  year = {2002},
  doi = {10.1063/1.1515951},
}

@article{Elliott06_3764,
  title = {{Ozone-Based Atomic Layer Deposition of Alumina from TMA: Growth, Morphology, and Reaction Mechanism}},
  author = {S. D. Elliott and G. Scarel and C. Wiemer and M. Fanciulli and G. Pavia},
  journal = CM,
  volume = {18},
  pages = {3764--3773},
  year = {2006},
  doi = {10.1021/cm0608903},
}

@article{Rose10_347,
  title = {{In Situ Reaction Mechanism Studies on Ozone-Based Atomic Layer Deposition of Al2O3 and HfO2}},
  author = {M. Rose and J. Niinist{\"o} and I. Endler and J. W. Bartha and P. K{\"u}cher and M. Ritala},
  journal = ACSAMI,
  volume = {2},
  pages = {347--350},
  year = {2010},
  doi = {10.1021/am900807a},
}

@article{Rai10_13732,
  title = {{Surface Reaction Mechanisms during Ozone and Oxygen Plasma Assisted Atomic Layer Deposition of Aluminum Oxide}},
  author = {V. R. Rai and V. Vandalon and S. Agarwal},
  journal = L,
  volume = {26},
  pages = {13732--13735},
  year = {2010},
  doi = {10.1021/la101485a},
}

@article{Rai12_350,
  title = {{Influence of Surface Temperature on the Mechanism of Atomic Layer Deposition of Aluminum Oxide Using an Oxygen Plasma and Ozone}},
  author = {V. R. Rai and V. Vandalon and S. Agarwal},
  journal = L,
  volume = {28},
  pages = {350--357},
  year = {2012},
  doi = {10.1021/la201136k},
}

@article{Wood26_129391,
  title = {{UMA: A Family of Universal Models for Atoms}},
  author = {B. Wood and M. Dzamba and X. Fu and M. Gao and M. Shuaibi and L. Barroso-Luque and K. Abdelmaqsoud and V. Gharakhanyan and J. Kitchin and D. Levine and K. Michel and A. Sriram and T. Cohen and A. Das and S. Sahoo and A. Rizvi and Z. Ulissi and L. Zitnick},
  journal = NIPS,
  volume = {38},
  pages = {143528--143564},
  year = {2025},
  doi = {10.52202/085713-4310},
}

@article{Provazza26_08129,
  title = {{Accelerating Quantum-Classical Auxiliary-Field Quantum Monte Carlo with Shadow-Trained Neural Quantum States}},
  author = {J. Provazza and O. Knitter and J. J. Goings and E. Epifanovsky and C. Chen and M. Roetteler and L. Zhao},
  journal = {Preprint at https://doi.org/10.48550/arXiv.2611.08129},
  year = {2026},
  doi = {10.48550/arXiv.2611.08129},
}

@article{Jiang26_08151,
  title = {{Machine Learning Quantum Data to Accelerate Quantum Monte Carlo}},
  author = {T. Jiang and A. Zhao and S. Kumar and J. Nigam and E. Rosenberg and R. Babbush and A. D. Baczewski and W. J. Huggins and J. Lee},
  journal = {Preprint at https://doi.org/10.48550/arXiv.2611.08151},
  year = {2026},
  doi = {10.48550/arXiv.2611.08151},
}

@article{Seal25_e2513693122,
  title = {{Weighted Active Space Protocol for Multireference Machine-Learned Potentials}},
  author = {A. Seal and S. Perego and M. R. Hennefarth and U. Raucci and L. Bonati and A. L. Ferguson and M. Parrinello and L. Gagliardi},
  journal = PNAS,
  volume = {122},
  number = {38},
  pages = {e2513693122},
  year = {2025},
  doi = {10.1073/pnas.2513693122},
}

@article{xiao25_9587,
  title={{NNQS-AFQMC: Neural Network Quantum States Enhanced Fermionic Quantum Monte Carlo}},
  author={Z-Y. Xiao and B. Kan and H. Ma and B. Zhao and H. Shang},
  journal=JCTC,
  volume={21},
  pages={9587--9600},
  year={2025},
  doi={10.1021/acs.jctc.5c01138},
}

@article{malone23_109,
  title={{IPIE: A Python-Based Auxiliary-Field Quantum Monte Carlo Program with Flexibility and Efficiency on CPUs and GPUs}},
  author={F. D. Malone and A. Mahajan and J. S. Spencer and J. Lee},
  journal=JCTC,
  volume={19},
  pages={109--121},
  year={2023},
  doi={10.1021/acs.jctc.2c00934},
}

@article{jiang24_162502,
  title={{Improved Modularity and New Features in IPIE: Toward Even Larger AFQMC Calculations on CPUs and GPUs at Zero and Finite Temperatures}},
  author={T. Jiang and M. K. A. Baumgarten and P.-F. Loos and A. Mahajan and A. Scemama and S. F. Ung and J. Zhang and F. D. Malone and J. Lee},
  journal=JCP,
  volume={161},
  pages={162502},
  year={2024},
  doi={10.1063/5.0225596},
}

@article{Weigend05_3297,
  title = {{Balanced Basis Sets of Split Valence, Triple Zeta Valence and Quadruple Zeta Valence Quality for H to Rn: Design and Assessment of Accuracy}},
  author = {F. Weigend and R. Ahlrichs},
  journal = PCCP,
  volume = {7},
  pages = {3297--3305},
  year = {2005},
  doi = {10.1039/B508541A},
}

@article{Weigend08_167,
  title = {{Hartree--Fock Exchange Fitting Basis Sets for H to Rn}},
  author = {F. Weigend},
  journal = JCC,
  volume = {29},
  pages = {167--175},
  year = {2008},
  doi = {10.1002/jcc.20702},
}

@article{Li25_1459,
  title = {{Introducing GPU Acceleration into the Python-Based Simulations of Chemistry Framework}},
  author = {R. Li and Q. Sun and X. Zhang and G. K.-L. Chan},
  journal = JPCA,
  volume = {129},
  pages = {1459--1468},
  year = {2025},
  doi = {10.1021/acs.jpca.4c05876},
}

@article{Wu25_e70008,
  title = {{Enhancing GPU-Acceleration in the Python-Based Simulations of Chemistry Framework}},
  author = {X. Wu and Q. Sun and Z. Pu and T. Zheng and W. Ma and W. Yan and X. Yu and Z. Wu and M. Huo and X. Li and W. Ren and S. Gong and Y. Zhang and W. Gao},
  journal = WCMS,
  pages = {e70008},
  year = {2025},
  doi = {10.1002/wcms.70008},
}

@article{Lehtola18_1,
  title = {{Recent Developments in Libxc --- A Comprehensive Library of Functionals for Density Functional Theory}},
  author = {S. Lehtola and C. Steigemann and M. J. T. Oliveira and M. A. L. Marques},
  journal = SOFTX,
  volume = {7},
  pages = {1--5},
  year = {2018},
  doi = {10.1016/j.softx.2017.11.002},
}

@article{Eyring35_107,
  author = {H. Eyring},
  title = {{The Activated Complex in Chemical Reactions}},
  journal = JCP,
  volume = {3},
  pages = {107--115},
  year = {1935},
  doi = {10.1063/1.1749604},
}

@article{Truhlar96_12771,
  author = {D. G. Truhlar and B. C. Garrett and S. J. Klippenstein},
  title = {{Current Status of Transition-State Theory}},
  journal = JPC,
  volume = {100},
  pages = {12771--12800},
  year = {1996},
  doi = {10.1021/jp953748q},
}

@article{Behler07_146401,
  author = {J. Behler and M. Parrinello},
  title = {{Generalized Neural-Network Representation of High-Dimensional Potential-Energy Surfaces}},
  journal = PRL,
  volume = {98},
  pages = {146401},
  year = {2007},
  doi = {10.1103/PhysRevLett.98.146401},
}

@article{Unke21_10142,
  author = {O. T. Unke and S. Chmiela and H. E. Sauceda and M. Gastegger and I. Poltavsky and K. T. Sch{\"u}tt and A. Tkatchenko and K.-R. M{\"u}ller},
  title = {{Machine Learning Force Fields}},
  journal = CR,
  volume = {121},
  pages = {10142--10186},
  year = {2021},
  doi = {10.1021/acs.chemrev.0c01111},
}

@article{Cohen12_289,
  author = {A. J. Cohen and P. Mori-S{\'a}nchez and W. Yang},
  title = {{Challenges for Density Functional Theory}},
  journal = CR,
  volume = {112},
  pages = {289--320},
  year = {2012},
  doi = {10.1021/cr200107z},
}

@article{Daru22_226001,
  author = {J. Daru and H. Forbert and J. Behler and D. Marx},
  title = {{Coupled Cluster Molecular Dynamics of Condensed Phase Systems Enabled by Machine Learning Potentials: Liquid Water Benchmark}},
  journal = PRL,
  volume = {129},
  pages = {226001},
  year = {2022},
  doi = {10.1103/PhysRevLett.129.226001},
}

@article{Chen23_4510,
  author = {M. S. Chen and J. Lee and H.-Z. Ye and T. C. Berkelbach and D. R. Reichman and T. E. Markland},
  title = {{Data-Efficient Machine Learning Potentials from Transfer Learning of Periodic Correlated Electronic Structure Methods: Liquid Water at AFQMC, CCSD, and CCSD(T) Accuracy}},
  journal = JCTC,
  volume = {19},
  pages = {4510--4519},
  year = {2023},
  doi = {10.1021/acs.jctc.2c01203},
}

@article{OBrien22_043210,
  author = {T. E. O'Brien and M. Streif and N. C. Rubin and R. Santagati and Y. Su and W. J. Huggins and J. J. Goings and N. Moll and E. Kyoseva and M. Degroote and C. S. Tautermann and J. Lee and D. W. Berry and N. Wiebe and R. Babbush},
  title = {{Efficient Quantum Computation of Molecular Forces and Other Energy Gradients}},
  journal = PRR,
  volume = {4},
  pages = {043210},
  year = {2022},
  doi = {10.1103/PhysRevResearch.4.043210},
}

@article{Goings25_12573,
  author = {J. J. Goings and K. Shin and S. Noh and W. Kyoung and D. Kim and J. Baek and M. Roetteler and E. Epifanovsky and L. Zhao},
  title = {{Molecular Properties in Quantum-Classical Auxiliary-Field Quantum Monte Carlo: Correlated Sampling with Application to Accurate Nuclear Forces}},
  journal = JCTC,
  volume = {21},
  pages = {12573--12591},
  year = {2025},
  doi = {10.1021/acs.jctc.5c01351},
}

@article{Wilk01_5243,
  author = {G. D. Wilk and R. M. Wallace and J. M. Anthony},
  title = {{High-$\kappa$ Gate Dielectrics: Current Status and Materials Properties Considerations}},
  journal = JAP,
  volume = {89},
  pages = {5243--5275},
  year = {2001},
  doi = {10.1063/1.1361065},
}

@article{Hoex06_042112,
  author = {B. Hoex and S. B. S. Heil and E. Langereis and M. C. M. van de Sanden and W. M. M. Kessels},
  title = {{Ultralow Surface Recombination of c-Si Substrates Passivated by Plasma-Assisted Atomic Layer Deposited Al$_2$O$_3$}},
  journal = APL,
  volume = {89},
  pages = {042112},
  year = {2006},
  doi = {10.1063/1.2240736},
}

@article{Kalemos08_054312,
  author = {A. Kalemos and A. Mavridis},
  title = {{Electronic Structure and Bonding of Ozone}},
  journal = JCP,
  volume = {129},
  pages = {054312},
  year = {2008},
  doi = {10.1063/1.2960629},
}

@article{Miliordos14_2808,
  author = {E. Miliordos and S. S. Xantheas},
  title = {{On the Bonding Nature of Ozone (O$_3$) and Its Sulfur-Substituted Analogues SO$_2$, OS$_2$, and S$_3$: Correlation between Their Biradical Character and Molecular Properties}},
  journal = JACS,
  volume = {136},
  pages = {2808--2817},
  year = {2014},
  doi = {10.1021/ja410726u},
}

@inproceedings{Batatia22_11423,
  author = {I. Batatia and D. P. Kov{\'a}cs and G. N. C. Simm and C. Ortner and G. Cs{\'a}nyi},
  title = {{MACE: Higher Order Equivariant Message Passing Neural Networks for Fast and Accurate Force Fields}},
  booktitle = {Advances in Neural Information Processing Systems},
  volume = {35},
  pages = {11423--11436},
  year = {2022},
  doi = {10.52202/068431-0830},
}

@article{Schneider2017_085007,
  title = {{ATK-ForceField: A New Generation Molecular Dynamics Software Package}},
  author = {J. Schneider and J. Hamaekers and S. T. Chill and S. Smidstrup and J. Bulin and R. Thesen and A. Blom and K. Stokbro},
  journal = MSMSE,
  volume = {25},
  pages = {085007},
  year = {2017},
  doi = {10.1088/1361-651X/aa8ff0},
}

@article{Shirts08_124105,
  title = {{Statistically Optimal Analysis of Samples from Multiple Equilibrium States}},
  author = {M. R. Shirts and J. D. Chodera},
  journal = JCP,
  volume = {129},
  pages = {124105},
  year = {2008},
  doi = {10.1063/1.2978177},
}

@article{Sidky20_e1737742,
  title = {{Machine Learning for Collective Variable Discovery and Enhanced Sampling in Biomolecular Simulation}},
  author = {H. Sidky and W. Chen and A. L. Ferguson},
  journal = MP,
  volume = {118},
  number = {5},
  pages = {e1737742},
  year = {2020},
  doi = {10.1080/00268976.2020.1737742},
}

@article{Fu24_1774,
  title = {{Collective Variable-Based Enhanced Sampling: From Human Learning to Machine Learning}},
  author = {H. Fu and H. Bian and X. Shao and W. Cai},
  journal = JPCL,
  volume = {15},
  number = {6},
  pages = {1774--1783},
  year = {2024},
  doi = {10.1021/acs.jpclett.3c03542},
}

@article{Thiede16_084115,
  title = {{Eigenvector Method for Umbrella Sampling Enables Error Analysis}},
  author = {E. H. Thiede and B. Van Koten and J. Weare and A. R. Dinner},
  journal = JCP,
  volume = {145},
  number = {8},
  pages = {084115},
  year = {2016},
  doi = {10.1063/1.4960649},
}

@article{Rydzewski21_6286,
  title = {{Multiscale Reweighted Stochastic Embedding: Deep Learning of Collective Variables for Enhanced Sampling}},
  author = {J. Rydzewski and O. Valsson},
  journal = JPCA,
  volume = {125},
  number = {28},
  pages = {6286--6302},
  year = {2021},
  doi = {10.1021/acs.jpca.1c02869},
}

@article{Kienlein24_2643,
  title = {{Comprehensive Analysis of Coupled Proline Cis--Trans States in Bradykinin Using $\omega$BP-REMD Simulations}},
  author = {M. Kienlein and M. Zacharias and M. M. Reif},
  journal = JCTC,
  volume = {20},
  number = {6},
  pages = {2643--2654},
  year = {2024},
  doi = {10.1021/acs.jctc.3c01356},
}

\section*{Acknowledgements}
We thank Claudio Girotto for assistance with QPU scheduling, Oliver Knitter and Jonathan Mei for helpful machine learning discussions, and Lazaro Calderin and Adam DeConinck for assistance with high performance computing resources. 
This research was funded entirely by IonQ and Synopsys, and received no external funding. 

\section*{AI statement}
The authors used Claude (Fable 5.2 and Opus
5.5) and Codex (Astra 6.2 and Astra 6.3) for code implementations, manuscript preparation, and review. All results were reviewed and validated by the authors.

\section*{Author contributions}

J.P. project planning, system selection, structure sampling, DFT calibration, QC-AFQMC, MLFF, data analysis. 
A.M.K. DFT calibration, system selection.
A.H. project management. J.G. QC-AFQMC
L.Z. project planning, QC-AFQMC. M.R. project planning. C.C. project planning, structure sampling, DFT calibration, label generation, quantum chemistry diagnostic, MLFF, and data analysis. P.L. and C.E. MLFF. S.S. project planning.
All authors participated in the discussions and the draft of the article.

\section*{Competing interests}

All authors are employees of IonQ, Inc. or Synopsys, Inc.

\end{document}


\maketitle
\tableofcontents
\clearpage

\section*{Overview}
\addcontentsline{toc}{section}{Overview}

This Supplementary Information describes the computational workflow used to connect electronic structure calculations, quantum measurements, multifidelity learning, and reactive molecular simulation. Supplementary Notes 1--3 describe reference configuration triaging, density functional calibration, and the dense energy and force dataset. Supplementary Note 4 presents the MSD AFQMC and QC-AFQMC calculations. Supplementary Notes 5 and 6 describe multifidelity model training and the free energy analysis.

\section*{Supplementary Note 1: Reference configuration triaging}
\addcontentsline{toc}{section}{Supplementary Note 1: Reference configuration triaging}
\label{suppnote:triaging}

Reference configuration triaging is performed independently within the five local configuration ensembles centered on I2a1, TS3c1, I3c1, TS3d1 and I3d1, which are generated by normal mode perturbations of the corresponding structure reported by Kayanuma \textit{et al.}\cite{Kayanuma21_26282} The two AFQMC subsets are then selected using complementary electronic structure diagnostics.

For the quantum circuit targets, we evaluate density fitted UHF CCSD(T) energies in the def2-TZVP basis using PySCF.\cite{pyscf,Weigend05_3297} Within each local ensemble, we rank the configurations according to the fraction of the CCSD(T) correlation energy contributed by the perturbative triples correction, $\eta_{(T)}$. The configuration with the largest value is selected for QPU simulation, giving one quantum circuit target per ensemble and five targets in total. Conventional coupled cluster amplitude diagnostics are recorded but do not enter this ranking.\cite{Nielsen99_568,Duan20_6640}

The classical MSD AFQMC subset is selected independently using $N_{\mathrm{FOD}}$. This is a more scalable approach than the coupled cluster-based diagnostic used for QPU triaging, and we use it here to identify structures for the larger MSD AFQMC subset. We calculate this diagnostic using neutral restricted TPSS/def2-TZVP calculations with density fitting and a fictitious electronic temperature of 5,000 K.\cite{Grimme15_12308}. We retain the ten configurations with the largest $N_{\mathrm{FOD}}$ value in each local configuration ensemble, giving 50 MSD AFQMC structures.

\section*{Supplementary Note 2: System specific density functional calibration}
\addcontentsline{toc}{section}{Supplementary Note 2: System specific density functional calibration}
\label{suppnote:dft-calibration}

This note gives additional details on the calibration set, the selection of $\lambda$ and $\omega$, and the fitted functional. The canonical values correspond to the published functional with $\omega=0.30$.\cite{Head-Gordon16_214110,Najibi18_5725,Grimme11_1456} The 14 linear coefficients are $c_{\mathrm{x},ij}$ for exchange, $c_{\mathrm{ss},ij}$ for same-spin correlation and $c_{\mathrm{os},ij}$ for opposite-spin correlation. The D3(BJ) parameters were not refitted as $\omega$ is varied. All errors are given with respect to relative energies in kcal\,mol$^{-1}$ after removal of composition offsets. Of the 1,120 calibration geometries, 594 have a UHF reference with a spin square above 0.05 (mean 0.95), and 526 do not, so calibration set does include geometries with a spin contaminated reference.

The calibration set has 1,120 geometries. The first 1,000 are sampled around the 14 structures of the initial network. The other 120 lie between the conformer clusters. We note that significant spin contamination is observed in this region, so only structures with a spin square below 0.1 in both the UHF reference and the DFT solution were retained. The set spans the full reaction network provided by Ref. \citenum{Kayanuma21_26282}, and thus has two compositions: $\mathrm{AlC_3H_9O}$ for the 89 geometries of I3a1 (following release of molecular oxygen) and $\mathrm{AlC_3H_9O_3}$ for the others. For calibration, we partition train, validation, and test subsets by geometry at a ratio of 80:10:10.

For calibration geometry $g$, the reference energy is represented as
\begin{equation}
E_g^{\mathrm{Ref}}\approx E_g^{\mathrm{DFT}}(\boldsymbol\theta)+\epsilon_g,
\label{eq:supp-calibration-offset}
\end{equation}
where $\boldsymbol\theta$ contains the free coefficients and $\epsilon_g=\sum_A n_{gA}\epsilon_A$ is the composition dependent energy offset. Here, $n_{gA}$ is the number of atoms of element $A$ in geometry $g$ and $\epsilon_A$ is its fitted elemental offset. The offsets act as one constant for each composition. They are eliminated by variable projection on the training set and applied unchanged to the validation and test sets. Writing $\Delta E_g(\boldsymbol\theta)=E_g^{\mathrm{DFT}}(\boldsymbol\theta)-E_g^{\mathrm{Ref}}$, the calibration objective is
\begin{equation}
\begin{aligned}
\mathcal L_{\mathrm{cal}}(\boldsymbol\theta)
&=\min_{\{\epsilon_A\}}\frac{1}{N}\sum_{g=1}^{N}\left[\Delta E_g(\boldsymbol\theta)+\epsilon_g\right]^2 \\
&\quad+\frac{\lambda}{P}\sum_{j=1}^{P}\left(\frac{\theta_j-\theta_j^0}{s_j}\right)^2,
\end{aligned}
\label{eq:supp-calibration}
\end{equation}
where $N$ is the number of training geometries, $P=13$ is the number of free coefficients, $\boldsymbol\theta^0$ contains the canonical values, and energies are in Hartree. The ridge penalty discourages departures from the canonical functional. The prior widths $s_j$ set the allowed scale of each coefficient change, while $\lambda$ controls the overall regularization strength. Increasing $\lambda$ therefore keeps the fitted functional closer to the canonical coefficients at the cost of a larger training error.

\begin{figure}[H]
 
\centering
\includegraphics[width=\textwidth]{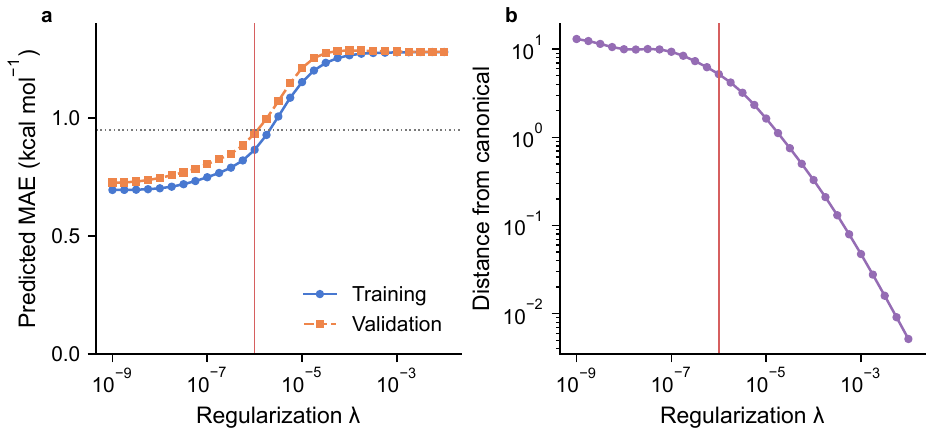}
\caption{Selection of the ridge strength. (a) Training and validation MAE predicted by the linear model at the density of the first SCF round. The dotted line marks the threshold of 0.95\,kcal\,mol$^{-1}$. (b) Distance of the fitted coefficients from canonical. The vertical line marks the selected $\lambda$.}
\label{fig:lambda}
\end{figure}

For each value of $\omega$, the first fit scans $\lambda$ on a grid. We subsequently select the largest $\lambda$ for which the predicted validation MAE is at most 0.95\,kcal\,mol$^{-1}$, $c_{\mathrm{x},00}$ remains strictly within its allowed interval, and the exchange enhancement factor remains positive. The target validation MAE is 1.0\,kcal\,mol$^{-1}$. We impose the lower threshold of 0.95\,kcal\,mol$^{-1}$ to allow a 0.05\,kcal\,mol$^{-1}$ margin between the linear model prediction and the subsequent SCF calculation. Supplementary Fig.~\ref{fig:lambda} and Supplementary Table~\ref{tab:lambda} show the detailed $\lambda$ scan for the selected value $\omega=0.35$. Supplementary Table~\ref{tab:omega} gives the first fit at each $\omega$ of the scan described in Methods. The values in the table are predictions of the linear model.

\begin{table}[H]
 
\centering
\caption{Ridge scan near the selected $\lambda$. Errors are predicted by the linear model.}
\label{tab:lambda}
\small
\begin{tabular}{@{}lrrrr@{}}
\toprule
$\lambda$ & Training MAE & Validation MAE & Distance & Minimum exchange factor \\
\midrule
$1.8\times10^{-7}$ & 0.77 & 0.83 & 8.43 & 0.84 \\
$3.2\times10^{-7}$ & 0.79 & 0.85 & 7.33 & 0.90 \\
$5.6\times10^{-7}$ & 0.82 & 0.88 & 6.26 & 0.94 \\
$1.0\times10^{-6}$ (selected) & 0.87 & 0.94 & 5.22 & 0.89 \\
$1.8\times10^{-6}$ & 0.93 & 1.00 & 4.19 & 0.84 \\
$3.2\times10^{-6}$ & 1.01 & 1.07 & 3.21 & 0.78 \\
$5.6\times10^{-6}$ & 1.09 & 1.15 & 2.34 & 0.73 \\
\bottomrule
\end{tabular}
\end{table}

\begin{table}[H]

\centering
\caption{First fit at each range separation parameter. Distance is the Euclidean norm of the change of the 14 linear coefficients from canonical.}
\label{tab:omega}
\small
\begin{tabular}{@{}lrrrr@{}}
\toprule
$\omega$ & $\lambda$ & Validation MAE & Distance & Short range exact exchange \\
\midrule
0.25 & $1.8\times10^{-8}$ & 0.93 & 13.27 & 0.371 \\
0.30 & $1.0\times10^{-7}$ & 0.93 & 10.48 & 0.193 \\
0.35 & $1.0\times10^{-6}$ & 0.94 & 5.22 & 0.069 \\
0.40 & $1.8\times10^{-6}$ & 1.13\,$^{\dagger}$ & 3.43 & 0.008 \\
\bottomrule
\end{tabular}
\end{table}

We note that, at $\omega=0.40$, we found no $\lambda$ that satisfies the rule of having validation MAE less than 0.95 \,kcal\,mol$^{-1}$. The row shows the lowest validation MAE of a functional with $c_{\mathrm{x},00}<1$ and a positive exchange enhancement factor.

\begin{figure}[H]
 
\centering
\includegraphics[width=\textwidth]{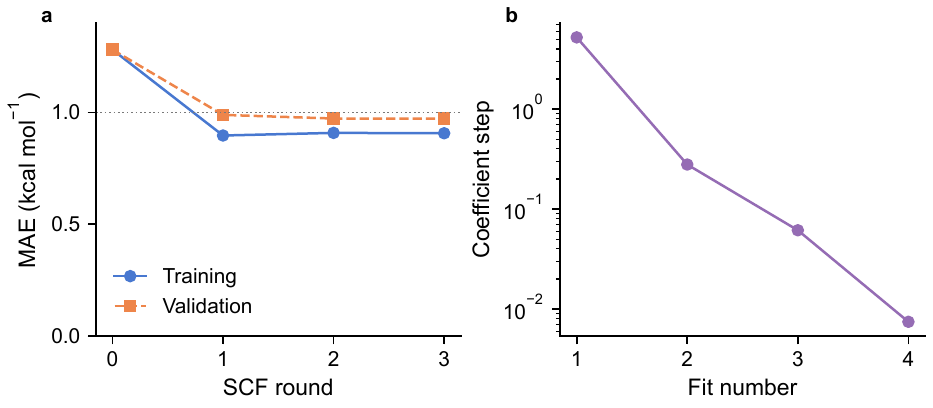}
\caption{Density functional calibration. (a) Training and validation MAEs after each SCF round. (b) Coefficient changes after each fit. Fit 4 was not propagated.}
\label{fig:rounds}
\end{figure}

Round 0 is the SCF with the canonical linear coefficients and $\omega=0.35$. Each later round is the SCF with the coefficients of the preceding fit. Rounds 1 and 2 use the training and validation sets. Round 3 uses all sets and gives the reported errors (Supplementary Fig.~\ref{fig:rounds}, Supplementary Table~\ref{tab:rounds}). One further fit at the density of round 3 moves the coefficients by 0.007 and is not used.

\begin{table}[H]
 
\centering
\caption{SCF iteration history. Predicted is the validation MAE from the preceding linear fit. Exact exchange is the short range fraction, and step is the Euclidean norm of the subsequent coefficient change.}
\label{tab:rounds}
\small
\begin{tabular}{@{}lrrrrrr@{}}
\toprule
Round & Training MAE & Validation MAE & Predicted & Distance & Exact exchange & Step \\
\midrule
0 & 1.28 & 1.28 & & 0 & 0.150 & 5.22 \\
1 & 0.90 & 0.99 & 0.94 & 5.22 & 0.069 & 0.28 \\
2 & 0.91 & 0.97 & 0.97 & 5.41 & 0.077 & 0.06 \\
3 & 0.91 & 0.97 & 0.97 & 5.41 & 0.076 & 0.007 \\
\bottomrule
\end{tabular}
\end{table}

Supplementary Table~\ref{tab:coefficients} lists the canonical and calibrated values for the coefficients. The largest relative change is that of $c_{\mathrm{x},10}$, which decreases by 80\% to about six times its sampling error. Supplementary Table~\ref{tab:conditions} compares simulation readouts with canonical and calibrated functional parameters. The fit constrains only $c_{\mathrm{x},00}$ and the same spin correlation energy. The maximum of the exchange enhancement factor exceeds the local Lieb--Oxford bound for the canonical functional also, and the fit increases it.

The prior widths are computed from the canonical coefficients $\theta_j^0$ before any fitting. The width $s_j$ divides the change of coefficient $j$ in the ridge penalty of the calibration objective (Methods), so a larger width lets the coefficient move farther from its canonical value. The calculation has three steps.
\begin{enumerate}
\item Compute the geometric mean of the magnitudes of the $P=13$ free canonical coefficients, $G=\bigl(\prod_{k=1}^{P}|\theta_k^0|\bigr)^{1/P}=1.897$. The held coefficient $c_{\mathrm{os},00}$ is not included.
\item Set $s_j=|\theta_j^0|/G=0.527\,|\theta_j^0|$. For example, $c_{\mathrm{x},01}$ has $s=1.007/1.897=0.531$ and $c_{\mathrm{os},21}$ has $s=8.812/1.897=4.645$.
\item Multiply the width of $c_{\mathrm{x},00}$ by 0.1, which gives $s=0.1\times0.850/1.897=0.045$.
\end{enumerate}
Step 2 lets each coefficient move in proportion to its magnitude while step 3 keeps the short range exact exchange fraction near its canonical value.

\begin{table}[H]
 
\centering
\caption{Calibrated functional coefficients. Sampling errors are one standard deviation from fits without the same spin bound. The held coefficient $c_{\mathrm{os},00}$ has no prior width.}
\label{tab:coefficients}
\small
\begin{tabular}{@{}lrrrrr@{}}
\toprule
Coefficient & Canonical & Prior width & Calibrated & Sampling error & Change (\%) \\
\midrule
$c_{\mathrm{x},00}$ & 0.850 & 0.045 & 0.924 & 0.003 & $+9$ \\
$c_{\mathrm{x},01}$ & 1.007 & 0.531 & 1.606 & 0.042 & $+59$ \\
$c_{\mathrm{x},10}$ & 0.259 & 0.137 & 0.051 & 0.009 & $-80$ \\
$c_{\mathrm{ss},00}$ & 0.443 & 0.233 & 0.386 & 0.019 & $-13$ \\
$c_{\mathrm{ss},04}$ & $-1.437$ & 0.757 & $-0.821$ & 0.051 & $+43$ \\
$c_{\mathrm{ss},10}$ & $-4.535$ & 2.390 & $-3.166$ & 0.091 & $+30$ \\
$c_{\mathrm{ss},20}$ & $-3.390$ & 1.787 & $-4.335$ & 0.111 & $-28$ \\
$c_{\mathrm{ss},43}$ & 4.278 & 2.255 & 5.562 & 0.112 & $+30$ \\
$c_{\mathrm{os},00}$ & 1.000 & & 1.000 & held & 0 \\
$c_{\mathrm{os},10}$ & 1.358 & 0.716 & 2.028 & 0.021 & $+49$ \\
$c_{\mathrm{os},20}$ & 2.924 & 1.541 & 3.717 & 0.074 & $+27$ \\
$c_{\mathrm{os},21}$ & $-8.812$ & 4.645 & $-13.569$ & 0.264 & $-54$ \\
$c_{\mathrm{os},60}$ & $-1.390$ & 0.733 & $-1.240$ & 0.028 & $+11$ \\
$c_{\mathrm{os},61}$ & 9.142 & 4.819 & 9.680 & 0.366 & $+6$ \\
\bottomrule
\end{tabular}
\end{table}

\begin{table}[H]
 
\centering
\caption{Physical conditions and energy ranges in Hartree.}
\label{tab:conditions}
\small
\begin{tabularx}{\textwidth}{@{}>{\raggedright\arraybackslash}Xrr@{}}
\toprule
Condition & Canonical & Calibrated \\
\midrule
Same spin correlation energy, range & $-0.12$ to $-0.03$ & $-0.107$ to $-0.020$ \\
Opposite spin correlation energy, range & $-2.07$ to $-1.54$ & $-1.79$ to $-1.30$ \\
Total correlation energy, range & $-2.18$ to $-1.57$ & $-1.88$ to $-1.33$ \\
Short range exact exchange & 0.150 & 0.076 \\
Minimum of the exchange enhancement factor & 0.59 & 0.87 \\
Maximum of the exchange enhancement factor (local Lieb--Oxford bound 1.804) & 2.12 & 2.58 \\
Unrestricted geometries with a closed shell solution (of 594) & 95 & 97 \\
Mean spin square of the unrestricted geometries & 0.66 & 0.65 \\
\bottomrule
\end{tabularx}
\end{table}

\begin{figure}[H]
 
\centering
\includegraphics[width=\textwidth]{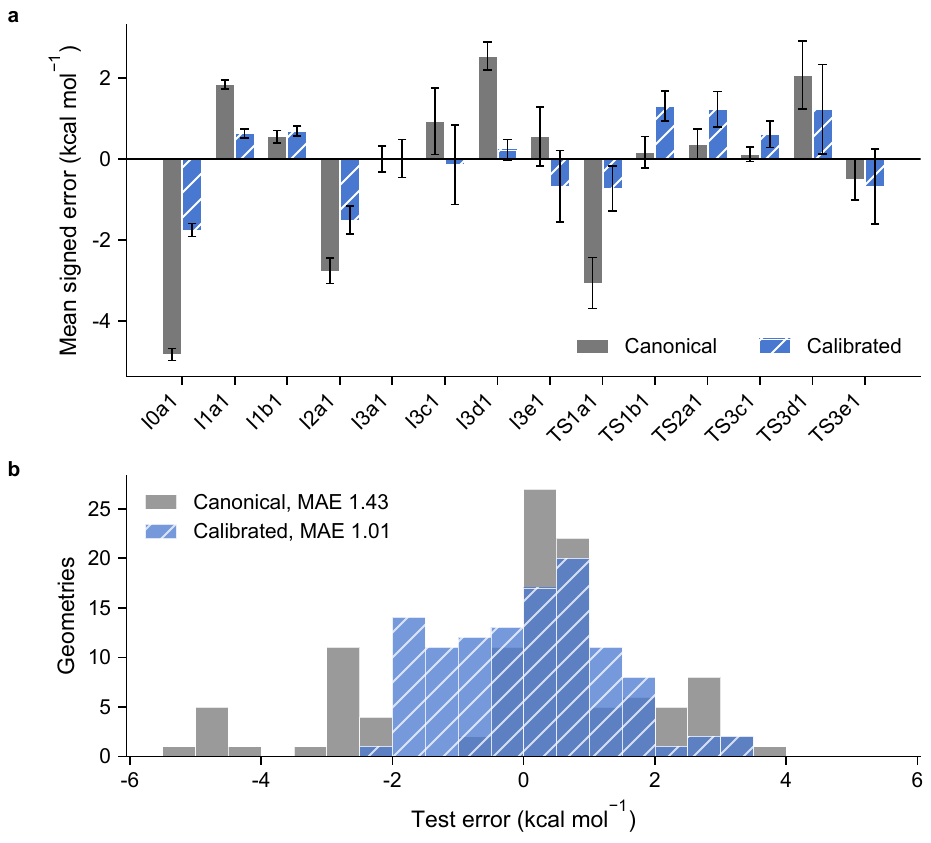}
\caption{Functional calibration errors. (a) Family mean signed errors with standard deviations. (b) Error distributions for the 112 test geometries.}
\label{fig:families}
\end{figure}

Supplementary Table~\ref{tab:groups} resolves the errors of the main text by SCF type, and Supplementary Table~\ref{tab:families} and Supplementary Fig.~\ref{fig:families} by family. Geometries assigned to unrestricted Kohn--Sham theory have about twice the error of those assigned to restricted theory. The standard error of the MAE is 0.07\,kcal\,mol$^{-1}$ for the test set and 0.06\,kcal\,mol$^{-1}$ for the validation set, under the assumption of independent geometries.

\begin{table}[H]
 
\centering
\caption{Calibrated functional errors by SCF group. UKS and RKS denote unrestricted and restricted Kohn--Sham theory, respectively.}
\label{tab:groups}
\small
\begin{tabular}{@{}llrrr@{}}
\toprule
Set & Group & Geometries & MAE & Largest error \\
\midrule
Training & UKS & 468 & 1.17 & 4.28 \\
Training & RKS & 428 & 0.62 & 3.66 \\
Validation & UKS & 59 & 1.21 & 2.64 \\
Validation & RKS & 53 & 0.71 & 2.36 \\
Test & UKS & 67 & 1.26 & 3.03 \\
Test & RKS & 45 & 0.64 & 3.47 \\
\bottomrule
\end{tabular}
\end{table}

\begin{table}[H]
 
\centering
\caption{Errors by structural family for all 1,120 geometries. Parentheses give the number of added geometries.}
\label{tab:families}
\small
\begin{tabular}{@{}lrrrr@{}}
\toprule
Family & Geometries & Canonical mean error & Calibrated mean error & Calibrated MAE \\
\midrule
I0a1 & 71 (0) & $-4.83$ & $-1.76$ & 1.76 \\
I1a1 & 71 (0) & $+1.83$ & $+0.62$ & 0.62 \\
I1b1 & 71 (0) & $+0.55$ & $+0.68$ & 0.68 \\
I2a1 & 71 (0) & $-2.77$ & $-1.51$ & 1.51 \\
I3a1 & 89 (18) & $0.00$ & $+0.01$ & 0.21 \\
I3c1 & 104 (32) & $+0.93$ & $-0.15$ & 0.75 \\
I3d1 & 79 (7) & $+2.54$ & $+0.22$ & 0.27 \\
I3e1 & 122 (50) & $+0.56$ & $-0.68$ & 1.02 \\
TS1a1 & 71 (0) & $-3.07$ & $-0.74$ & 0.74 \\
TS1b1 & 71 (0) & $+0.16$ & $+1.30$ & 1.30 \\
TS2a1 & 71 (0) & $+0.37$ & $+1.22$ & 1.22 \\
TS3c1 & 73 (1) & $+0.11$ & $+0.60$ & 0.65 \\
TS3d1 & 81 (9) & $+2.06$ & $+1.22$ & 1.47 \\
TS3e1 & 75 (3) & $-0.51$ & $-0.68$ & 0.94 \\
\bottomrule
\end{tabular}
\end{table}

Methods gives the SCF settings and the assignment of restricted and unrestricted Kohn--Sham theory. Density fitting uses the def2 Coulomb and exchange fitting basis.\cite{Weigend05_3297,Weigend08_167} Unrestricted calculations start from the saved density of the preceding round when one exists. The 14 coefficients, the exact exchange fractions and $\omega$ are supplied to Libxc as external parameters of $\omega$B97M-V, the VV10 term is switched off and D3(BJ) is added.\cite{Lehtola18_1} Rounds 1 to 3 ran on graphics processing units with GPU4PySCF 1.9.2.\cite{Li25_1459,Wu25_e70008}

\section*{Supplementary Note 3: Dense DFT energies and forces}
\addcontentsline{toc}{section}{Supplementary Note 3: Dense DFT energies and forces}
\label{suppnote:dense-dft}

The dense DFT configuration pool spans the 14 structural families of the full reaction network. Configurations are generated using normal mode displacements, molecular dynamics at several temperatures, imaginary mode scans along the reaction pathways, and 500\,K umbrella sampling of hydrogen transfer, carbon--oxygen bond formation, and dioxygen binding to aluminum. The umbrella sampling trajectories use MACE-MP-0 models trained on the available DFT labels. We apply greedy farthest point sampling to normalized SOAP vectors to select a structurally diverse subset for DFT labeling.\cite{Bartok13_184115} Complete trajectories from 15\% of the umbrella sampling replicas are reserved for testing. Supplementary Table~\ref{tab:dense-final} summarizes the labeled candidate pool of 28,112 structures. After electronic structure and dataset qualification, 23,744 configurations are admitted and divided into fixed training, validation, and test partitions containing 18,978, 2,383, and 2,383 configurations, respectively. The calibrated DFT and multifidelity models use the same low fidelity partitions.

\begin{table}[H]
\centering
\caption{Low fidelity configurations by sampling source and data split. Training counts include validation. The initial held out set contains 1,636 molecular dynamics frames from complete trajectories and 990 normal mode displacements.}
\label{tab:dense-final}
\small
\begin{tabularx}{\textwidth}{@{}>{\raggedright\arraybackslash}Xrrrr@{}}
\toprule
Configuration source & Structures & Training & Held out & Open shell lowest solution \\
\midrule
Initial selection & 25,000 & 22,374 & 2,626 & 15,285 \\
Hydrogen transfer and C--O formation & 1,001 & 852 & 149 & 220 \\
C--O formation & 833 & 717 & 116 & 576 \\
Hydrogen transfer and O$_2$ binding & 1,278 & 1,080 & 198 & 911 \\
\midrule
Labeled candidate pool & 28,112 & 25,023 & 3,089 & 16,992 \\
\bottomrule
\end{tabularx}
\end{table}

For each geometry, we use the settings described in Supplementary Table~\ref{tab:dense-settings} along with the following protocol for DFT energy and force labeling:
\begin{enumerate}
\item A restricted calculation gives the restricted energy and gradient.
\item An open shell candidate is made from a fast triplet calculation with one spin flipped, followed by a fast unrestricted relaxation.
\item A candidate with a spin square below 0.01 is the closed shell solution, and no full unrestricted calculation is run.
\item A candidate whose energy is more than 0.001\,Hartree above the restricted energy is a higher state, and no full unrestricted calculation is run.
\item Otherwise a full unrestricted calculation is converged from the candidate, and its energy, gradient and spin square are stored.
\item The lowest label is the lower of the two converged energies.
\end{enumerate}

\begin{table}[H]
 
\centering
\caption{Settings of the dense DFT calculations.}
\label{tab:dense-settings}
\small
\begin{tabularx}{\textwidth}{@{}>{\raggedright\arraybackslash}p{0.25\textwidth}>{\raggedright\arraybackslash}X@{}}
\toprule
Setting & Value \\
\midrule
Functional & Calibrated $\omega$B97M with D3(BJ) dispersion, $\omega=0.35$ \\
Basis & def2-TZVP with density fitting \\
Grid & Level 3 \\
SCF thresholds & Energy $10^{-10}$\,Hartree, orbital gradient $10^{-6}$ \\
SCF attempts & First: direct inversion in the iterative subspace, 100 cycles. Second: second order solver with the same thresholds. Third: thresholds of $10^{-7}$\,Hartree and $10^{-4}$ \\
Charge and multiplicity & Neutral singlet \\
Software & GPU4PySCF 1.9.2. D3(BJ) is evaluated on CPU \\
\bottomrule
\end{tabularx}
\end{table}

Supplementary Table~\ref{tab:dense-result} summarizes the labeling statistics for the initial selection.

\begin{table}[H]
 
\centering
\caption{Labeling outcomes for the initial 25,000 structures.}
\label{tab:dense-result}
\small
\begin{tabularx}{\textwidth}{@{}>{\raggedright\arraybackslash}p{0.55\textwidth}>{\raggedright\arraybackslash}X@{}}
\toprule
Item & Value \\
\midrule
Structures with a lowest label and a restricted label & 25,000 of 25,000 \\
Lowest solution is open shell & 15,285 (61\%) \\
Energy of these relative to the restricted solution & Median $-7.7$\,kcal\,mol$^{-1}$, largest $-168$\,kcal\,mol$^{-1}$ \\
Largest spin square of a lowest solution & 2.04 \\
Restricted labels from the second order solver & 515 \\
Restricted labels with the third, looser thresholds & 9 \\
Computing time & 153 GPU hours on NVIDIA A100 units \\
\bottomrule
\end{tabularx}
\end{table}

The functional and settings are given in Supplementary Table~\ref{tab:dense-settings}. For each frame, the unrestricted search starts from the open shell candidate and from the densities of the preceding and following frames in the same series. The lowest converged energy defines the label. On a common held out set of 265 simulation frames, the energy errors are 17.0, 3.2, and 1.6\,kcal\,mol$^{-1}$ for force fields trained on the initial selection and the first two expanded datasets, respectively. The same 25,000 structures were labeled with the canonical functional by the same protocol. Supplementary Table~\ref{tab:dense-compare} gives the difference between the two label sets after the median energy difference of each composition is removed.

\begin{table}[H]
 
\centering
\caption{Differences between calibrated and canonical labels for the initial 25,000 structures. Energy differences are in kcal\,mol$^{-1}$, and force differences are root mean square values over Cartesian components for each structure in kcal\,mol$^{-1}$\,\AA$^{-1}$.}
\label{tab:dense-compare}
\small
\begin{tabular}{@{}llrrrr@{}}
\toprule
Surface & Quantity & Mean & Median & 95th percentile & Largest \\
\midrule
Lowest & Absolute energy difference & 1.38 & 1.07 & 2.92 & 45.1 \\
Lowest & Force difference & 2.50 & 2.48 & 2.86 & 34.9 \\
Restricted & Absolute energy difference & 1.20 & 0.82 & 2.57 & 95.4 \\
Restricted & Force difference & 2.58 & 2.49 & 2.88 & 28.0 \\
\bottomrule
\end{tabular}
\end{table}

\section*{Supplementary Note 4: MSD AFQMC and QC-AFQMC energy labels}
\addcontentsline{toc}{section}{Supplementary Note 4: MSD AFQMC and QC-AFQMC energy labels}
\label{suppnote:afqmc}

AFQMC labels use full space stochastic propagation with an explicitly defined trial representation. MSD AFQMC uses a classically constructed multideterminant trial. QC-AFQMC uses quantum measurements to construct the active space trial information while retaining classical propagation with the full molecular Hamiltonian.\cite{zhao26_033061,Provazza26_08129} In the present work, QC-AFQMC is implemented using the shadow-trained NQS-AFQMC protocol described below. The two methods provide energy only high fidelity data in the present workflow.

The classical MSD AFQMC set contains 50 geometries, comprising ten screened configurations from each of the I2a1, TS3c1, I3c1, TS3d1 and I3d1 local configuration ensembles. For each geometry, we construct a full singlet CASCI$(12e,10o)$ trial and retain all 44,100 determinants in the $(6\alpha,6\beta)$ active-space basis. We begin from the validated CAS$(10e,8o)$ orbital frame of the corresponding local configuration ensemble, rigidly align the target geometry, and transport the orbitals using WASP with a 0.15\,\AA{} neighbor cutoff and orthonormalization against the target overlap.\cite{Seal25_e2513693122} The active space is enlarged by adding one occupied and one virtual direction ranked by their MINAO projections. We then relax the inactive and external orbital degrees of freedom while holding the enlarged active space fixed, after which the final CASCI problem is solved in the resulting orbital frame. The same transport, enlargement and constrained relaxation procedure is used for all 50 geometries.

Both AFQMC approaches propagate the full neutral singlet molecular Hamiltonian with all 64 electrons in 277 def2-TZVP spatial orbitals. For the five QC-AFQMC targets, the prepared trial contains 27 inactive doubly occupied spatial orbitals and a $(10e,8o)$ active trial expressed in eight spatial molecular orbitals optimized using constrained CASSCF. These orbitals are selected from O 2p, Al valence and reactive C/H valence character. The remaining external orbitals are absent from the active CI expansion but remain part of the propagated full molecular Hamiltonian. The two-electron integrals are represented by a modified Cholesky decomposition with a threshold of $10^{-8}$. The classical MSD AFQMC calculations use the GPU implementation of \textsc{ipie}~\cite{malone23_109} with 512 walkers per independent seed, a time step of $0.005\,E_{\mathrm h}^{-1}$ and measurement blocks of 100 propagation steps, corresponding to $0.5\,E_{\mathrm h}^{-1}$. Walker stabilization is applied every four steps and population control every ten steps. Each seed energy is averaged after its prescribed discard interval. Its stochastic standard error is obtained from the unbiased variance of the block energies and an automatic window estimate of the integrated autocorrelation time.\cite{malone23_109} For each geometry, the energy is taken as the mean of the independent seed estimates with equal weight and its standard error is the larger of the uncertainty propagated from the individual seeds and the standard error across the seed means. Family values are averages of the ten geometry energies with equal weight, with their sampling errors combined in quadrature.

Matchgate-shadow measurements were performed on IonQ Forte Enterprise using 16-qubit circuits, with one qubit representing each active-space spin orbital. For each structure, we used 50,000 randomized matchgate measurement bases with a single shot for each basis. The shadows estimate the complex overlaps with query Slater determinants that train the NQS.\cite{huggins22_416,wan23_629,Provazza26_08129} All five trials use one LUCJ layer. Each optimized LUCJ state contains an outer spin resolved orbital rotation $U_1$. We omit this rotation from the compact Bell assisted quantum circuit and account for it classically when evaluating determinant overlaps. At the logical circuit level, omitting the outer rotation reduces the physical trial circuit from 268 to 156 CNOT gates per structure, a reduction of approximately 42\%. The compact Bell assisted circuit used for shadow measurements contains 165 CNOT gates. An all-to-all translation to the native IonQ gate set gives the same counts in native ZZ gates. These counts exclude the randomized matchgate measurement rotations and terminal readout. Writing $\Gamma$ for second quantization, the state prepared by the compact circuit is
\begin{equation}
\lvert\phi_{\mathrm c}\rangle
=
\Gamma(B)\lvert\Psi_{\mathrm{LUCJ}}\rangle,
\qquad
B=\operatorname{diag}
\left(U_{1,\alpha}^{\dagger},U_{1,\beta}^{\dagger}\right).
\label{eq:supp-compact-lucj}
\end{equation}
For a determinant with occupied orbital matrices $A_\alpha$ and $A_\beta$, the physical-frame overlap is therefore
\begin{equation}
\langle A\vert\Psi_{\mathrm{LUCJ}}\rangle
=
\left\langle
U_{1,\alpha}^{\dagger}A_\alpha,
U_{1,\beta}^{\dagger}A_\beta
\middle|
\phi_{\mathrm c}
\right\rangle.
\label{eq:supp-classical-lucj-rotation}
\end{equation}
Thus, the two complex $8\times8$ matrices are applied once to each determinant query during classical overlap evaluation. The resulting exported CI and NQS coefficient vectors are already expressed in the physical active orbital frame. No additional orbital rotation is applied when the NQS is used as the AFQMC trial.

The query determinants are generated independently for each structure by a preliminary phaseless AFQMC calculation using the molecular Hamiltonian in a basis of 277 spatial orbitals and a canonical Hartree--Fock determinant for importance sampling and walker initialization. The full system contains 32 $\alpha$ and 32 $\beta$ electrons. We propagate 1,024 walkers for 200 blocks of 20 steps using a time step of $0.005\,E_{\mathrm h}^{-1}$ and random seed 42. One complete walker population is saved every ten blocks, corresponding to imaginary times $\tau=1,\ldots,20\,E_{\mathrm h}^{-1}$. Each saved full-space walker is reduced by virtual correlation embedding to a pair of $(8\times5)$ matrices for the occupied active-space orbitals. The complex embedding factors are retained in the calculation provenance, while the NQS targets are normalized active space overlaps without these factors. This procedure gives 20,480 determinant--overlap pairs per molecular structure. We assign these rows to fixed training, validation and test partitions in a 70:15:15 ratio using seed 42, which gives 14,336, 3,072 and 3,072 rows, respectively. Only the training partition enters the parameter optimization and overlap calibration. The validation partition is used to monitor the training trajectory and assess plateau behavior. The test partition enters neither the optimization nor the production selection criteria and is used only to report overlap errors for the test queries in Supplementary Fig.~\ref{fig:supp-nqs-test-error}.

The active space trial is represented by the normalized autoregressive NQS introduced in Ref.~\citenum{Provazza26_08129},
\begin{equation}
\lvert\Psi_{\theta,A}\rangle=\sum_x\psi_\theta(x)\lvert x\rangle,\qquad
\psi_\theta(x)=\sqrt{p_\theta(x)}\exp[i\varphi_\theta(x)],
\label{eq:supp-nqs-state}
\end{equation}
where $x$ specifies the occupations of the eight spatial orbitals. Each orbital is represented by one of four tokens corresponding to empty, $\alpha$, $\beta$, and doubly occupied configurations. The probability $p_\theta(x)$ is factorized into orbital conditional probabilities, which permits direct sampling from the normalized model. Conditional masks restrict its support to $(N_\alpha,N_\beta)=(5,5)$, leaving 3,136 allowed determinants. The modulus network contains one causal transformer block with an embedding dimension of 16, two attention heads, and a feed forward dimension of 64. The phase network is a multilayer perceptron with two 64-neuron hidden layers and rectified linear unit activations. The NQS for the eight orbital active space contains 13,096 neural network parameters.

The complex determinant overlaps are optimized using AdamW with a learning rate of $2.5\times10^{-3}$, $(\beta_1,\beta_2)=(0.9,0.999)$, $\epsilon=10^{-8}$ and a neural network weight decay of $10^{-2}$. Gradients are clipped to unit norm. Each optimization contains 20,000 parameter updates with a minibatch of 1,792 walker rows. Eight updates traverse the training partition once, giving 2,500 cumulative training epochs. A variational neural annealing term with initial coefficient 0.01 is held fixed for the first 5\% of the updates and then reduced to zero using a quintic schedule. These settings follow the shadow-trained NQS protocol of Ref.~\citenum{Provazza26_08129}.

The production selection protocol scans seven logarithmically spaced ridge coefficients between $10^{-3}$ and $3\times10^3$. For each value, three NQS optimizations are performed with seeds 123, 456 and 789 using the same 50,000 measured QPU shadows for that structure. We select the final checkpoint from each individual training and then retain a committee of three states only when every pair of normalized NQSs has a squared fidelity of at least 0.99. The production trial is the individual checkpoint with the lowest active space Rayleigh energy among all members of the retained committees, following Eq.~23 of Ref.~\citenum{Provazza26_08129}. This committee criterion controls random seed dependence while preserving a selection rule based on energy that can also be applied when exact state fidelities are unavailable.

The resulting QPU scans for I2a1, TS3c1, I3c1, TS3d1 and I3d1 are shown in Supplementary Fig.~\ref{fig:supp-nqs-ridge}. A total of 29 of the 35 committees pass the pairwise fidelity criterion. The selected trials are seed 789 at $\lambda=0.012$ for I2a1, seed 123 at the same ridge coefficient for TS3c1, seed 123 at $\lambda=0.144$ for I3c1, seed 789 at $\lambda=0.012$ for TS3d1 and seed 456 at $\lambda=249.805$ for I3d1. Fig.~3c of the main text gives their squared fidelities to the ideal LUCJ states.

\begin{figure}[t]
\centering
\begin{minipage}[t]{0.49\textwidth}
\textbf{a}\par\vspace{0.25em}
\includegraphics[width=\linewidth]{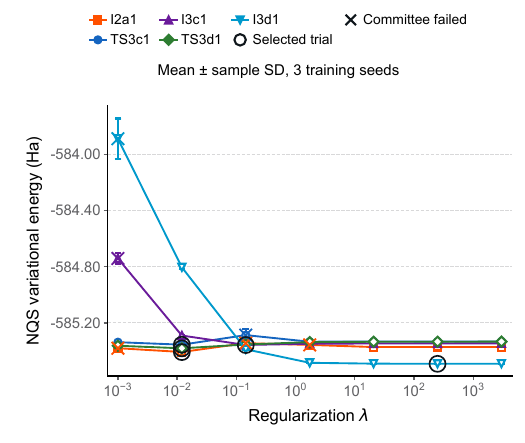}
\end{minipage}\hfill
\begin{minipage}[t]{0.49\textwidth}
\textbf{b}\par\vspace{0.25em}
\includegraphics[width=\linewidth]{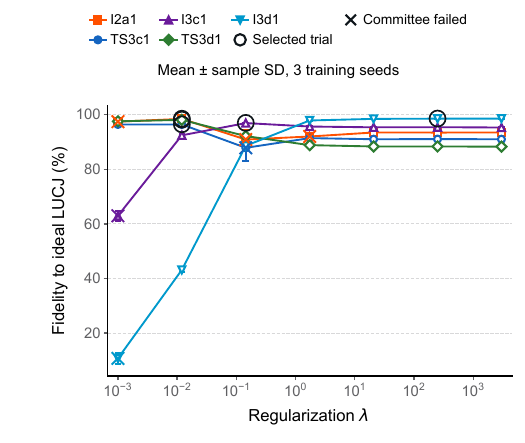}
\end{minipage}
\caption{Regularization dependence of the shadow-trained NQS. Active-space Rayleigh energies (\textbf{a}) and fidelities to ideal LUCJ states (\textbf{b}) are shown for five structures. Points and error bars give means and one standard deviation across three training seeds using 50,000 QPU shadows per structure. Crosses denote committees below the 0.99 pairwise fidelity criterion, and open rings denote selected trials.}
\label{fig:supp-nqs-ridge}
\end{figure}

\begin{figure}[H]
\centering
\includegraphics[width=0.50\textwidth]{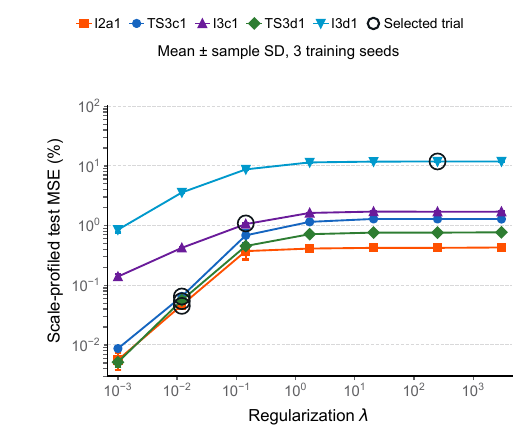}
\caption{Test overlap errors of the shadow-trained NQS. The metric is $100\min_c\sum_i|c\widehat{O}_i-O_i|^2/\sum_i|O_i|^2$, where the complex scalar $c$ removes global scale and phase. Points and error bars give means and one standard deviation across three training seeds. Open rings mark selected trials. The 3,072 test queries per structure are excluded from fitting and trial selection.}
\label{fig:supp-nqs-test-error}
\end{figure}

\clearpage

\begin{figure}[H]
\centering
\includegraphics[width=\textwidth]{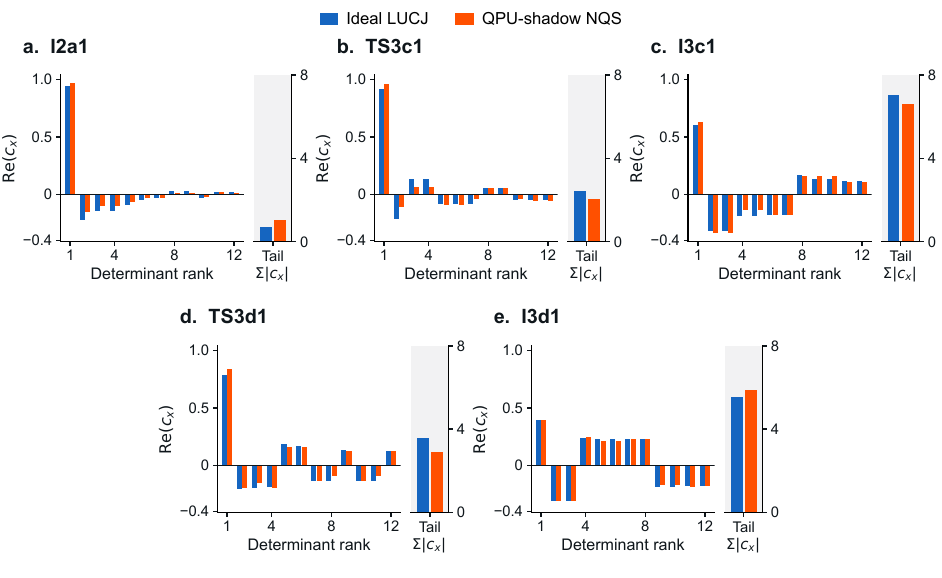}
\caption{Determinant coefficients of the ideal LUCJ (blue) and QPU-trained NQS (orange) states. Panels (\textbf{a}--\textbf{e}) show the real parts of the 12 largest ideal coefficients after phase alignment for I2a1, TS3c1, I3c1, TS3d1 and I3d1. Tail bars give $\sum_x|c_x|$ over the remaining 3,124 determinants.}
\label{fig:supp-nqs-determinants}
\end{figure}

To characterize the states independently of the displayed determinant ordering, we diagonalize the one body reduced density matrix of a matched CASCI$(10e,8o)$ state in the same frozen orbital space. The determinant basis is the final $C_1$ symmetry protected set of spatial molecular orbitals produced by constrained CASSCF optimization. The fifth and sixth natural occupations are 1.799 and 0.205 for I2a1, 1.796 and 0.204 for TS3c1, 1.982 and 0.018 for I3c1, 1.601 and 0.399 for TS3d1 and 1.980 and 0.020 for I3d1. Thus, the multiconfigurational character within this active space is structure dependent and is most pronounced for TS3d1. The matched ideal LUCJ trials closely reproduce these CASCI occupations. These fixed active space states are not exact full molecular ground states or projected AFQMC wave functions.

Supplementary Table~\ref{tab:supp-nqs-energies} reports the variational correlation energies and NQS-AFQMC total energies for the five target structures. Supplementary Table~\ref{tab:supp-matched-afqmc} compares the corresponding QC-AFQMC and MSD AFQMC energies at the same geometries.

\begin{table}[H]
\centering
\caption{Variational correlation and NQS-AFQMC total energies for the five target structures. Variational energies are relative to a common optimized RHF reference within each row and reported in $\mathrm{m}E_h$. Full-space NQS-AFQMC energies are reported in $E_h$ with sampling standard errors from estimator blocks 51--300.}
\label{tab:supp-nqs-energies}
\small
\begin{tabular*}{\textwidth}{@{\extracolsep{\fill}}lrrrr@{}}
\toprule
Structure & \shortstack{Ideal LUCJ\\$\Delta E_{\mathrm{var}}$ ($\mathrm{m}E_h$)} & \shortstack{QPU NQS\\$\Delta E_{\mathrm{var}}$ ($\mathrm{m}E_h$)} & \shortstack{Ideal NQS-AFQMC\\Total ($E_h$)} & \shortstack{QPU NQS-AFQMC\\Total ($E_h$)} \\
\midrule
I2a1 & $-94.61$ & $-81.48$ & $-587.041\pm0.002$ & $-587.036\pm0.002$ \\
TS3c1 & $-96.29$ & $-67.34$ & $-587.014\pm0.003$ & $-587.011\pm0.003$ \\
I3c1 & $-17.42$ & $+0.71$ & $-587.120\pm0.003$ & $-587.109\pm0.003$ \\
TS3d1 & $-114.47$ & $-102.63$ & $-587.036\pm0.002$ & $-587.034\pm0.003$ \\
I3d1 & $-35.08$ & $-16.94$ & $-587.137\pm0.002$ & $-587.132\pm0.003$ \\
\bottomrule
\end{tabular*}
\end{table}

\begin{table}[H]
\centering
\caption{Matched MSD AFQMC and QC-AFQMC energies for the five target geometries. Absolute energies are reported in $E_h$ with one sampling standard error. MSD AFQMC values average four independent seeds, and QC-AFQMC values use estimator blocks 51--300. Energy differences are reported in kcal\,mol$^{-1}$ with sampling errors combined in quadrature.}
\label{tab:supp-matched-afqmc}
\small
\begin{tabular*}{\textwidth}{@{\extracolsep{\fill}}lrrr@{}}
\toprule
Structure & \shortstack{MSD AFQMC\\Total ($E_h$)} & \shortstack{QC-AFQMC\\Total ($E_h$)} & \shortstack{$E_{\mathrm{QC}}-E_{\mathrm{MSD}}$\\(kcal\,mol$^{-1}$)} \\
\midrule
I2a1 & $-587.019\pm0.003$ & $-587.036\pm0.002$ & $-11.04\pm2.39$ \\
TS3c1 & $-587.0143\pm0.002$ & $-587.011\pm0.003$ & $+2.24\pm2.26$ \\
I3c1 & $-587.111\pm0.001$ & $-587.109\pm0.003$ & $+1.21\pm1.94$ \\
TS3d1 & $-587.020\pm0.002$ & $-587.034\pm0.003$ & $-8.79\pm2.39$ \\
I3d1 & $-587.137\pm0.001$ & $-587.132\pm0.003$ & $+2.79\pm1.83$ \\
\bottomrule
\end{tabular*}
\end{table}

Production NQS-AFQMC evaluates the walker overlap, force bias and local energy by stochastic sampling from the NQS, following the shadow-trained NQS-AFQMC formulation.\cite{Provazza26_08129,xiao25_9587} Walkers are initialized from the Hartree--Fock determinant and propagated using the GPU implementation of \textsc{ipie}.\cite{malone23_109,jiang24_162502} Each calculation uses 1,280 walkers, a time step of $0.005\,E_{\mathrm h}^{-1}$, 20 propagation steps per energy block and 800 NQS samples per walker. We propagate 300 blocks, corresponding to $30\,E_{\mathrm h}^{-1}$ of imaginary time, and discard the first 50 blocks as equilibration. The NQS Markov chains are initialized with 1,000 burn in steps and advanced by 25 sweeps after each AFQMC propagation step. Population control and walker stabilization are applied every five propagation steps.

\section*{Supplementary Note 5: Multifidelity force field training}
\addcontentsline{toc}{section}{Supplementary Note 5: Multifidelity force field training}
\label{suppnote:multifidelity}

The production fit uses the low fidelity training partition containing 18,978 configurations with energies and forces. The complete high fidelity dataset contains 1,175 energy observations on 1,120 unique geometries. Its training partition contains 941 observations on 896 unique geometries, comprising 896 UHF CCSD(T), 40 classical MSD AFQMC and five QPU NQS-AFQMC energies. The validation and test partitions each contain 112 UHF CCSD(T) and five classical MSD AFQMC observations. All five QPU NQS-AFQMC energies are included in the training partition. Each AFQMC geometry also carries a UHF CCSD(T) label, so the number of high fidelity observations exceeds the number of unique geometries.

The DFT-trained and multifidelity MLFFs are initialized independently from the same pretrained MACE-MP-0 medium potential. Both MLFFs are trained for 160 epochs, with the DFT-trained MLFF using the low fidelity energies and forces and the multifidelity MLFF using the same low fidelity training partition together with the 941 high fidelity energy observations. The production DFT-trained and multifidelity checkpoints are selected at epochs 160 and 120, respectively, using their frozen validation partitions.

The low fidelity contribution to the training objective is a pointwise Smooth L1 loss on the energy per atom with coefficient 1 and a mean absolute loss on the Cartesian force components with coefficient 100. The high fidelity contribution instead uses relative energies. For two configurations $i$ and $j$ evaluated using the same electronic structure method $m$ and having the same stoichiometry $c$, the residual is defined as
\begin{equation}
r_{ij}^{(m,c)}=\left[E_{\mathrm H}(\mathbf R_i)-E_{\mathrm H}(\mathbf R_j)\right]-\left[E_i^{(m)}-E_j^{(m)}\right],
\label{eq:supp-high-fidelity-residual}
\end{equation}
where $E_{\mathrm H}$ is the energy predicted by the single high fidelity head. The corresponding high fidelity objective is
\begin{equation}
\mathcal L_{\mathrm H}=\sum_m \pi_m\sum_c \rho_{c\mid m}\left\langle\ell_{1\,\mathrm{eV}}\!\left(r_{ij}^{(m,c)}\right)\right\rangle_{(i,j)\sim q_{m,c}},
\label{eq:supp-high-fidelity-loss}
\end{equation}
where $\ell_{1\,\mathrm{eV}}$ is a Smooth L1 loss with a transition scale of 1\,eV, $\pi_m$ is the method weight, $\rho_{c\mid m}$ is the composition weight conditional on the method, and $q_{m,c}$ is the pair sampling distribution within a method and composition stratum. UHF CCSD(T), MSD AFQMC and QC-AFQMC each contribute one third of the expected high fidelity loss. Within the UHF CCSD(T) contribution, the 16 atom and 14 atom compositions have conditional weights of $825/896$ and $71/896$, respectively, and pairs are sampled uniformly within each stratum. Within an AFQMC stratum, a pair is sampled with probability proportional to $(\sigma_i+\sigma_j)^{-2}$, where $\sigma_i$ and $\sigma_j$ are the sampling standard errors of the two energies. Each optimizer step draws 16 pairs with replacement, and each draw contributes with coefficient $1/16$. The global coefficient of $\mathcal L_{\mathrm H}$ is 1, and the high fidelity force coefficient is zero.

Because every difference in Eq.~\eqref{eq:supp-high-fidelity-residual} is formed within one method and stoichiometry, additive method and composition dependent energy offsets cancel. The three high fidelity sources therefore constrain one shared high fidelity head through their relative energy changes rather than through their absolute energy zeros. The resulting head is a weighted composite target, with equal expected loss assigned to each electronic structure method regardless of the number of available observations.

Validation and test errors are evaluated relative to one fixed training anchor within each electronic structure method and stoichiometry stratum. These anchors define the energy zero used for model selection and reporting, but they do not enter the pairwise training loss.

Table~\ref{tab:three-model-errors} compares the errors of the two potentials used for the free energy simulations and the pretrained MACE model.

\begin{table}[H]
\centering
\caption{Energy and force errors of the two potentials used for free energy simulations along with the pretrained MACE model. Energy errors use 117 withheld high fidelity labels, while force errors use the common 2,383-geometry DFT test set.}
\label{tab:three-model-errors}
\small
\begin{tabularx}{\textwidth}{@{}>{\raggedright\arraybackslash}p{0.25\textwidth}>{\centering\arraybackslash}X>{\centering\arraybackslash}X>{\centering\arraybackslash}X@{}}
\toprule
Model & High fidelity relative energy MAE (kcal\,mol$^{-1}$) & Reduction from preceding stage (\%) & DFT force component MAE (meV\,\AA$^{-1}$) \\
\midrule
Original MACE & 17.6 & -- & 367.0 \\
Calibrated DFT MLFF & 6.1 & 65.6 & 28.0 \\
Multifidelity MLFF & 3.5 & 43.1 & 263.0 \\
\bottomrule
\end{tabularx}
\end{table}

The method and composition resolved errors for the complete high fidelity test set are given in Table~\ref{tab:three-model-hf-by-method}.

\begin{table}[H]
\centering
\caption{Relative energy errors for the 117-observation high fidelity test set in kcal\,mol$^{-1}$. The five MSD AFQMC and 112 UHF CCSD(T) labels were excluded from high fidelity fitting and model selection. Relative energies use fixed training anchors within each method and stoichiometry.}
\label{tab:three-model-hf-by-method}
\footnotesize
\begin{tabularx}{\textwidth}{@{}>{\raggedright\arraybackslash}p{0.24\textwidth}>{\centering\arraybackslash}p{0.04\textwidth}>{\centering\arraybackslash}p{0.07\textwidth}>{\centering\arraybackslash}X>{\centering\arraybackslash}X>{\centering\arraybackslash}X@{}}
\toprule
Reference labels & $n$ & Metric & Original MACE & Calibrated DFT MLFF & Multifidelity MLFF \\
\midrule
MSD AFQMC, 16 atom & 5 & MAE & 18.5 & 5.1 & \textbf{3.0} \\
 & & RMSE & 25.9 & 9.1 & \textbf{4.0} \\
UHF CCSD(T), 16 atom & 103 & MAE & 17.7 & 7.5 & \textbf{4.1} \\
 & & RMSE & 21.8 & 10.1 & \textbf{5.5} \\
UHF CCSD(T), 14 atom & 9 & MAE & 5.3 & \textbf{1.3} & 1.6 \\
 & & RMSE & 11.8 & \textbf{3.2} & 3.5 \\
\bottomrule
\end{tabularx}
\end{table}

\section*{Supplementary Note 6: Free energy profiles and statistical analysis}
\addcontentsline{toc}{section}{Supplementary Note 6: Free energy profiles and statistical analysis}
\label{suppnote:free-energy}

We analyze the multifidelity MLFF and DFT-trained MLFF separately using common dynamics parameters and analysis definitions. Each trajectory begins from a Maxwell--Boltzmann velocity distribution that is scaled to an initial kinetic temperature of 500\,K. We use Langevin molecular dynamics with a time step of 0.5\,fs and a friction coefficient of $0.01\,\mathrm{fs}^{-1}$ and we remove the center-of-mass momentum.

The free energy surfaces are constructed with respect to smooth pair weighted distances that allow symmetry related atoms to exchange their reactive roles without introducing discontinuities. For each candidate reacting pair $p$, we define $r_{\mathrm f,p}(\mathbf R)$ and $r_{\mathrm b,p}(\mathbf R)$ as the forming and breaking distances, respectively, and assign the normalized weight
\begin{equation}
w_p(\mathbf R)=
\frac{
\exp\!\left\{-\alpha\left[r_{\mathrm f,p}(\mathbf R)-r_{\mathrm b,p}(\mathbf R)\right]\right\}
}{
\displaystyle\sum_q
\exp\!\left\{-\alpha\left[r_{\mathrm f,q}(\mathbf R)-r_{\mathrm b,q}(\mathbf R)\right]\right\}
},
\label{eq:supp-pair-weight}
\end{equation}
where we choose $\alpha=10\,\text{\AA}^{-1}$, and define
\begin{equation}
\xi_{\mathrm f}(\mathbf R)=\sum_p w_p(\mathbf R)r_{\mathrm f,p}(\mathbf R),
\qquad
\xi_{\mathrm b}(\mathbf R)=\sum_p w_p(\mathbf R)r_{\mathrm b,p}(\mathbf R).
\label{eq:supp-pair-weighted-cvs}
\end{equation}
For hydrogen transfer, the candidate pairs of atoms combine each hydrogen bound to the reactive carbon with each oxygen of the dioxygen. The ``forming'' coordinate is the hydrogen--oxygen distance, and the corresponding ``breaking'' coordinate is the carbon--hydrogen distance. For methyl transfer, the candidate pairs combine each aluminum-bound methyl carbon with each dioxygen oxygen. The ``forming'' coordinate is the carbon--oxygen distance, and the ``breaking'' coordinate is the aluminum--carbon distance. Each pair therefore uses the same candidate hydrogen or carbon to define its bond breaking and bond forming coordinates. These pair weighted coordinates are used for both umbrella biasing and projection of the free energy surfaces. The contribution to the harmonic potential in umbrella sampling window $k$ is given by
\begin{equation}
V_k(\mathbf R)=
\frac{\kappa_{\mathrm b,k}}{2}
\left[\xi_{\mathrm b}(\mathbf R)-\xi_{\mathrm b,k}^{0}\right]^2+
\frac{\kappa_{\mathrm f,k}}{2}
\left[\xi_{\mathrm f}(\mathbf R)-\xi_{\mathrm f,k}^{0}\right]^2.
\label{eq:supp-fixed-bond-umbrella}
\end{equation}
Within each window, equal force constants are applied to the forming and breaking coordinates in Eq.~\eqref{eq:supp-fixed-bond-umbrella}. Across the final ensembles, these force constants were $120$, $480$, or $960\,\mathrm{kcal\,mol^{-1}\,\text{\AA}^{-2}}$ for hydrogen transfer and $240$, $480$, or $960\,\mathrm{kcal\,mol^{-1}\,\text{\AA}^{-2}}$ for methyl transfer. The hydrogen-transfer windows also include auxiliary harmonic restraints on the shorter and longer aluminum--oxygen distances, the oxygen--oxygen distance, and the distance between the dioxygen midpoint and the original methoxy oxygen to maintain sampling within the intended oxygen-containing reaction channel. All umbrella restraints are used only to improve sampling and are removed during analysis with the multistate Bennett acceptance ratio (MBAR).\cite{Shirts08_124105}

Every trajectory also includes the common flat-bottom potential
\begin{equation}
V_{\mathrm{fb}}(\mathbf R)=
\frac{\kappa_{\mathrm{out}}}{2}
\sum_{i\ne\mathrm{Al}}
\left[
\max\!\left(0,r_{\mathrm{Al},i}-6\,\text{\AA}\right)
\right]^2,
\label{eq:supp-flat-bottom}
\end{equation}
where the sum includes every nonaluminum atom and $\kappa_{\mathrm{out}}=200\,\mathrm{kcal\,mol^{-1}\,\text{\AA}^{-2}}$. This potential prevents complete fragment separation and remains part of the target ensemble after the umbrella restraints are removed.

Because selected umbrella regions were extended adaptively, the final aggregate sampling totals differ between the two potentials. For methyl transfer, the multifidelity and DFT trained models retain $4.0$ and $2.0\,\mu\mathrm{s}$ of aggregate umbrella sampling, respectively. For hydrogen transfer, the largest connected MBAR components retain $12.7$ and $3.2\,\mu\mathrm{s}$ of aggregate umbrella sampling for the multifidelity and DFT trained models, respectively. These totals are calculated after discarding the first $2.0\,\mathrm{ps}$ of each trajectory. Collective variables are recorded every $5.0\,\mathrm{fs}$ and subsampled at $0.1\,\mathrm{ps}$ intervals for the MBAR analysis. Cartesian configurations used to evaluate the branch-specific geometric conditions are recorded every $0.5\,\mathrm{ps}$. Trajectory lengths vary because selected umbrella windows are extended adaptively.

To assess temporal stability, we refit the free energy surfaces using the first and second halves of the retained samples independently. The resulting barrier estimates differed by $0.19$ and $0.27\,\mathrm{kcal\,mol^{-1}}$ for methyl transfer and $1.63$ and $0.36\,\mathrm{kcal\,mol^{-1}}$ for hydrogen transfer for the multifidelity and DFT trained models, respectively.

Using the complete model energy, flat bottom potential, and each window's umbrella potential, we evaluate every retained configuration under every sampled window. We then use MBAR to remove the harmonic umbrella biases and obtain normalized configuration weights within each connected set of windows, while retaining the common flat bottom potential in the target ensemble.

Before projecting the reweighted configurations, we apply branch-specific geometric conditions to distinguish the pathways of interest from competing chemical transformations that overlap the same region of the collective-variable space. For methyl transfer, we require both distances between the original methoxy oxygen and the two aluminum-bound methyl carbons to be at least $1.70\,\text{\AA}$. This condition excludes formation of a carbon--oxygen bond involving the original methoxy oxygen rather than dioxygen. For hydrogen transfer, we require both aluminum--methyl carbon distances to remain below $2.50\,\text{\AA}$, which excludes configurations involving methyl dissociation. These conditions are evaluated using the retained Cartesian configurations after MBAR reweighting.

These conditions remove $0.29\%$ and $0.03\%$ of the reweighted probability mass from the hydrogen transfer ensembles obtained with the DFT trained and multifidelity models, respectively. The reweighted probability mass removed from either methyl transfer ensemble is nearly zero. Although the total excluded probability is small for the current application, these conditions intend to distinguish the intended pathways from competing transformations that occupy the same projected collective-variable space.\cite{Thiede16_084115,Rydzewski21_6286,Kienlein24_2643}

We project the weights of the configurations satisfying these conditions onto a two-dimensional grid with 0.10\,\AA{} bins in each collective variable. For grid bin $b$, the probability is $\widehat P_b=\sum_{n\in b}w_n$ and the Helmholtz free energy is $A_b=-k_{\mathrm B}T\ln\widehat P_b+C$. We exclude bins containing fewer than 20 retained configurations or having a local Kish effective sample size
\begin{equation}
N_{\mathrm{eff},b}=\frac{\left(\sum_{n\in b}w_n\right)^2}{\sum_{n\in b}w_n^2},
\label{eq:supp-mbar-kish}
\end{equation}
below five. The overlap matrix between sampled states is used to identify disconnected sets of umbrella windows, and free energy differences are reported only within a connected set.

For methyl transfer, the reactant region is defined by $1.80\leq\xi_{\mathrm b}\leq2.30\,\text{\AA}$ and $\xi_{\mathrm f}\geq2.50\,\text{\AA}$, while the product region satisfies $\xi_{\mathrm b}\geq2.70\,\text{\AA}$ and $\xi_{\mathrm f}\leq1.65\,\text{\AA}$. For hydrogen transfer, the corresponding regions are $0.95\leq\xi_{\mathrm b}\leq1.30\,\text{\AA}$ and $2.70\leq\xi_{\mathrm f}\leq3.80\,\text{\AA}$ for the reactant and $\xi_{\mathrm b}\geq2.50\,\text{\AA}$ and $\xi_{\mathrm f}\leq1.15\,\text{\AA}$ for the product. Within each region, we select the supported bin with the lowest free energy. We then identify the connecting path through the surface that minimizes the largest free energy encountered. The barrier is the highest free energy on this path relative to the selected reactant bin, and the product free energy difference is evaluated between the selected product and reactant bins.

\bibliographystyle{naturemag}
\bibliography{Journal_Short_Name,ionq}